\documentclass{article} 
\usepackage{iclr2027_conference,times}

\usepackage{amsmath,amsfonts,bm}

\def\eqref#1{equation~\ref{#1}}

\def\1{\bm{1}}

\DeclareMathAlphabet{\mathsfit}{\encodingdefault}{\sfdefault}{m}{sl}
\SetMathAlphabet{\mathsfit}{bold}{\encodingdefault}{\sfdefault}{bx}{n}

\usepackage{hyperref}
\usepackage{url}
\usepackage{kotex}
\usepackage{graphicx}
\usepackage{subcaption}
\usepackage{wrapfig}
\usepackage{booktabs}
\usepackage{multirow}
\usepackage{needspace}

\title{Rethinking Text-First Pretraining for Audio Language Models}

\iclrfinalcopy

\newcommand{\affil}[1]{\textsuperscript{#1}}
\newcommand{\authorname}[2]{\textbf{#1}\affil{#2}}

\author{%
\authorname{Joosung Lee}{1}\quad
\authorname{Shukjae Choi}{1}\quad
\authorname{Cheonbok Park}{1,2}\quad
\authorname{Shinyoung Joo}{1}\\
\authorname{Hwiyeol Jo}{1}\quad
\authorname{Soyoon Kim}{1}\quad
\authorname{Joonsuk Park}{1,3}\quad
\authorname{Jeonghoon Kim}{1,2}\thanks{Corresponding author.}\\[4pt]
\affil{1}NAVER CLOUD \quad
\affil{2}KAIST\quad
\affil{3}University of Richmond\\[2pt]
\texttt{\{rung.joo,jeonghoon.samuel\}@navercorp.com}
}
\begin{document}

\maketitle
\lhead{}
\renewcommand{\headrulewidth}{0pt}

\begin{abstract}
\emph{How should a fixed pretraining budget be allocated when extending a language model from text to audio?}
Large Audio Language Models (LALMs) are often built by starting from a pretrained text-only language model and then adding audio tokens through continued pretraining.
This text-first strategy reuses an already capable linguistic backbone, but it also commits part of the total training budget to a text-only objective before the model begins joint text--audio learning. Determining whether this sequential allocation is more effective than learning both modalities from the beginning requires a controlled comparison. We therefore compare text-first continued pretraining (CPT) with joint text--audio pretraining from scratch (SPT) under matched end-to-end training budgets.
We conduct a controlled sweep over training budgets, text--audio mixture ratios, and model scales while holding the decoder-only architecture and data sources fixed across CPT and SPT.
Across the evaluated settings, SPT generally achieves a better balance between text and audio performance than CPT.
Because cumulative text--audio allocations are matched, the observed gap cannot be explained by the budget consumed by text replay alone. Instead, the results highlight the importance of when the text-only and audio-side objectives are introduced during training.
SPT's advantage, however, does not appear to arise from simple positive cross-modal transfer, as the two objectives can still interfere.
Together, these findings are consistent with the view that allowing both objectives to shape the model throughout training supports a better balance between text and audio capabilities.
This trend extends to a Mixture-of-Experts architecture and a speech-generation objective, and persists after supervised fine-tuning on speech question answering.
\end{abstract}

\section{Introduction}
The success of Large Language Models (LLMs) has established autoregressive next-token prediction as a standard training paradigm for generative models~\citep{gpt3, llama, gemma3, qwen3}.
Building on this paradigm, Large Audio Language Models (LALMs) jointly model text and audio tokens within a single sequence, enabling a single model to support diverse tasks such as text understanding, text generation, speech understanding, and speech generation.
Many training curricula for LALMs follow a \emph{text-first pretraining} strategy~\citep{speechgpt, moshi, glm4voice, valle, spirit, stepaudio, llama_mimi}.
In this approach, an LLM is first pretrained on text and then undergoes continued pretraining on a mixture of text and audio tokens.
The motivation behind this recipe is that a strong text backbone already encodes linguistic knowledge, sequence modeling ability, and general reasoning capabilities.
Reusing such a pretrained LLM is therefore expected to provide an efficient and effective starting point for building LALMs, both in terms of token efficiency and downstream performance.

However, when text-backbone pretraining is included in a fixed end-to-end training budget, it is unclear whether allocating part of that budget to text-only pretraining is more effective than learning text and audio jointly from the beginning.
\citet{soda} show that text-first initialization does not always improve LALM training.
Their setup, however, targets an audio-centric model trained on a pretraining mixture of 95\% speech data and 5\% text-only data.
While informative, this setting differs from many practical LALM scenarios where preserving text capability alongside audio adaptation is an important objective.
\citet{han2026physics} show in vision--language pretraining that early joint training can outperform delayed modality integration.
It remains unclear whether this training-order effect extends to discrete-token LALMs and persists across training budgets, text--audio allocations, backbone choices, model scales, and model architectures.
The role of training order becomes particularly relevant when available pretrained checkpoints do not match the desired architecture, model scale, or tokenizer, requiring the text backbone to be trained as part of the end-to-end training budget.

To address this gap, we systematically compare text-first continued pretraining (CPT) with joint text--audio pretraining from scratch (SPT) under matched end-to-end training budgets including text-backbone pretraining.
For each CPT configuration, we construct an SPT counterpart with the same cumulative text and audio token allocation so that the comparison differs in training order.
We vary the end-to-end training budget, cumulative text--audio allocation, text backbone, and model scale, and further examine sensitivity to the optimization strategy at the CPT transition and the duration of text-only pretraining.
We additionally test whether the training-order effect extends to a Mixture-of-Experts architecture, a speech-generation objective, and downstream supervised fine-tuning.

Across the budget and scale sweeps, SPT generally achieves a better text--audio trade-off than CPT and exhibits more consistent audio performance across random seeds than Default CPT.
Transition-specific optimization and earlier audio introduction can narrow the gap between CPT and SPT, as can the use of a Mixture-of-Experts architecture.
The same overall trend extends to a speech-generation objective and persists after identical supervised fine-tuning on speech question answering.

Our main contributions are as follows.

\begin{itemize}

    \item We systematically compare text-first CPT and SPT under matched end-to-end training budgets. Across different training budgets, model scales, and cumulative text--audio allocations, SPT generally achieves a better balance between text and audio performance than CPT. SPT also exhibits more consistent audio performance across random seeds than Default CPT. We separately analyze how CPT depends on the choice of text backbone.

    \item We examine when CPT can narrow the gap with SPT. Both transition-specific optimization and earlier audio introduction can improve the CPT trade-off, while the gap between CPT and SPT is also reduced under a Mixture-of-Experts architecture.

    \item We show that the training-order effect extends beyond speech understanding. The same overall trend is observed for speech generation, and SPT retains an advantage after identical supervised fine-tuning on speech question answering.

    \item We provide practical guidance on when each strategy is most appropriate. When text-backbone pretraining is part of a fixed end-to-end training budget, SPT is generally more token-efficient. When a strong pretrained text checkpoint already matches the desired architecture, model scale, and tokenizer, CPT remains a practical alternative because the text backbone does not need to be trained again.

\end{itemize}

\section{Motivation}
\label{sec:motivation}

Prior work has shown that a pretrained text model can provide an effective initialization for speech language modeling. TWIST~\citep{twist} shows that text-pretrained initialization can outperform random initialization when both models receive the same speech-token adaptation budget. However, TWIST replaces the text vocabulary with speech tokens and trains only on speech-token sequences, so it does not address unified text–audio modeling. VoxtLM~\citep{voxtlm} further shows that text-pretrained initialization can benefit unified speech–text modeling, including text LM, speech LM, and ASR. However, it compares initialization strategies within a fixed multimodal training stage and does not account for the cost of pretraining the text backbone. It therefore does not answer whether text-first CPT is more token-efficient when text-backbone pretraining is included in the end-to-end training budget.

This distinction becomes important when the text backbone must be trained from scratch. In this case, text-only pretraining is not a free initialization but part of the end-to-end training budget. We therefore compare two training orders under the same cumulative text–audio token allocation: text-only pretraining followed by mixed CPT, and joint text–audio training from the beginning.

Although matched in cumulative text–audio token allocation, the two strategies differ in when the audio-side objective is introduced, which can lead to different training dynamics. In text-first CPT, the model first forms representations under the text-only objective and must later integrate the audio-side objective while preserving text capability. Text replay used for this preservation also consumes part of the CPT-stage budget. In SPT, by contrast, the text-only and audio-side objectives influence representation formation from the beginning. We therefore compare text-first CPT and SPT under a matched end-to-end training budget that includes text-backbone pretraining, and examine how training order affects the final text–audio trade-off.

\begin{table*}[t]
\centering
\footnotesize
\setlength{\tabcolsep}{4pt}

\begin{minipage}[t]{0.56\textwidth}
\centering
\caption{Token counts of the text and audio training data.}
\label{tab:training_dataset}
\vspace{0.3em}
\begin{tabular*}{\linewidth}{@{\extracolsep{\fill}}lcc@{}}
\toprule
Dataset & Audio & Text \\
\midrule
FineWeb-Edu & -- & 99.660B \\
\midrule
LibriSpeech & 0.087B & 0.010B \\
Common Voice & 0.152B & 0.014B \\
MLS English & 4.020B & 0.478B \\
GigaSpeech & 0.900B & 0.123B \\
VoxPopuli & 0.047B & 0.005B \\
People's Speech & 0.531B & 0.062B \\
\midrule
Total & 5.737B & 100.352B \\
\bottomrule
\end{tabular*}
\end{minipage}
\hfill
\begin{minipage}[t]{0.40\textwidth}
\centering
\caption{Text evaluation benchmarks.}
\label{tab:text_evaluation}
\vspace{0.3em}
\begin{tabular*}{\linewidth}{@{\extracolsep{\fill}}lcc@{}}
\toprule
Benchmark & Shot & Metric \\
\midrule
ARC-C & 25 & \texttt{acc} \\
HellaSwag & 10 & \texttt{acc} \\
WinoGrande & 5 & \texttt{acc} \\
PIQA & 0 & \texttt{acc} \\
OpenBookQA & 0 & \texttt{acc} \\
\bottomrule
\end{tabular*}
\end{minipage}

\vspace{-2mm}
\end{table*}

\section{Experimental Setup}
\label{sec:experimental_setup}

\subsection{Task Formulation}
We model text-only sequences and ASR sequences, consisting of audio tokens followed by transcript tokens, with a single decoder-only Transformer. Let \(L_t\) and \(L_a\) denote their autoregressive next-token losses, respectively; training minimizes \(L_\lambda=\lambda L_t+(1-\lambda)L_a\), where \(\lambda\) controls the data mixture.

\subsection{Model Architecture and Tokenizer}
\label{sec:model_architecture_tokenizer}
We use the publicly available Qwen2.5-1.5B architecture for reproducible experiments. 
For SPT, we randomly initialize the model and train it on text and audio from the beginning.
For text-first CPT, we first train a text-only backbone and then continue training it on a text--audio mixture.

We use the Qwen2.5 tokenizer for text and CosyVoice 3~\citep{cosyvoice3} for audio.
This provides a practical setup for building a discrete-token LALM by combining a text tokenizer with a strong discrete speech tokenizer.
CosyVoice converts 16 kHz speech into discrete semantic audio tokens at 25 tokens per second.
We build a unified Qwen--CosyVoice (QC) tokenizer by extending the Qwen2.5 vocabulary with audio-related tokens:
two boundary tokens, \texttt{<boa>} and \texttt{<eoa>}, and 6,561 audio tokens from \texttt{<aud\_0>} to \texttt{<aud\_6560>}.
The newly added audio-related token embeddings are randomly initialized from \(\mathcal{N}(0, 0.02^2)\), and the input embedding matrix is tied with the LM head.



\subsection{Training Dataset}
\label{sec:training_dataset}

We construct the training data from public text and audio corpora.
For text, we use FineWeb-Edu 100B~\citep{finewebedu}\footnote{https://huggingface.co/datasets/HuggingFaceFW/fineweb-edu/tree/main/sample/100BT}.
We construct the audio corpus by combining a broad set of large-scale publicly available English speech corpora: LibriSpeech~\citep{librispeech}, Common Voice~\citep{commonvoice}, MLS English~\citep{mls}, GigaSpeech~\citep{GigaSpeech2021},  VoxPopuli~\citep{voxpopuli}, and People's Speech~\citep{peoplespeech}.
All audio waveforms are tokenized with CosyVoice and mapped to the audio-token IDs of the QC tokenizer.
We use only tokenized train splits; test and dev splits are excluded.

Table~\ref{tab:training_dataset} reports the token counts.
Under the QC tokenizer, FineWeb-Edu contains about 99.66B text tokens, while the audio corpus contains about 5.737B audio tokens and 0.692B transcript text tokens.
The transcript tokens are used as part of the paired audio--text sequences, rather than as a separate text-only corpus.

During pretraining, we sample the text corpus and the audio corpus with a fixed mixture ratio.
SPT samples from both corpora from the beginning, whereas text-first CPT first trains a text-only backbone and then continues training on a mixture of the two corpora.

\subsection{Evaluation}
\label{sec:evaluation}
We evaluate the model by separately measuring text reasoning ability and speech understanding ability.

\paragraph{Text benchmarks.}

Text performance is evaluated with lm-evaluation-harness~\citep{eval-harness}.
We choose the benchmarks by referring to the evaluation protocols of
public pretrained LLMs from the Qwen~\citep{qwen25}, Gemma~\citep{gemma3}, and Llama~\citep{llama} families.
The benchmark suite focuses on commonsense and reasoning tasks.
Table~\ref{tab:text_evaluation} summarizes the benchmarks, few-shot settings,
and metrics.
We report the final text performance as the average score over the five benchmarks.

\paragraph{Speech benchmarks.}
Audio performance is evaluated with AudioBench ASR tasks~\citep{audiobench}.
Given a discrete audio token sequence, the model generates the corresponding transcript, and performance is measured by word error rate (WER) against the reference transcript.
We use three English ASR test sets: LibriSpeech test-clean, Common Voice 15 English test, and GigaSpeech test.
All speech benchmarks are evaluated in the zero-shot setting.
We report the final audio performance as the average WER over the three ASR benchmarks.
In the experimental results, we use $100-\mathrm{WER}$ as the audio performance score so that higher values indicate better performance.

Unless otherwise noted, all experimental results are averaged over three random seeds. The MoE and speech-generation extensions are evaluated using a single random seed due to computational cost.

\section{Results}
\label{sec:results}

\subsection{Comparing Pretraining Orders for Text--Audio Modeling}
\label{sec:pretraining_order_comparison}

\begin{figure*}[t]
\centering

\begin{subfigure}[t]{0.32\textwidth}
    \centering
    \includegraphics[width=\linewidth]{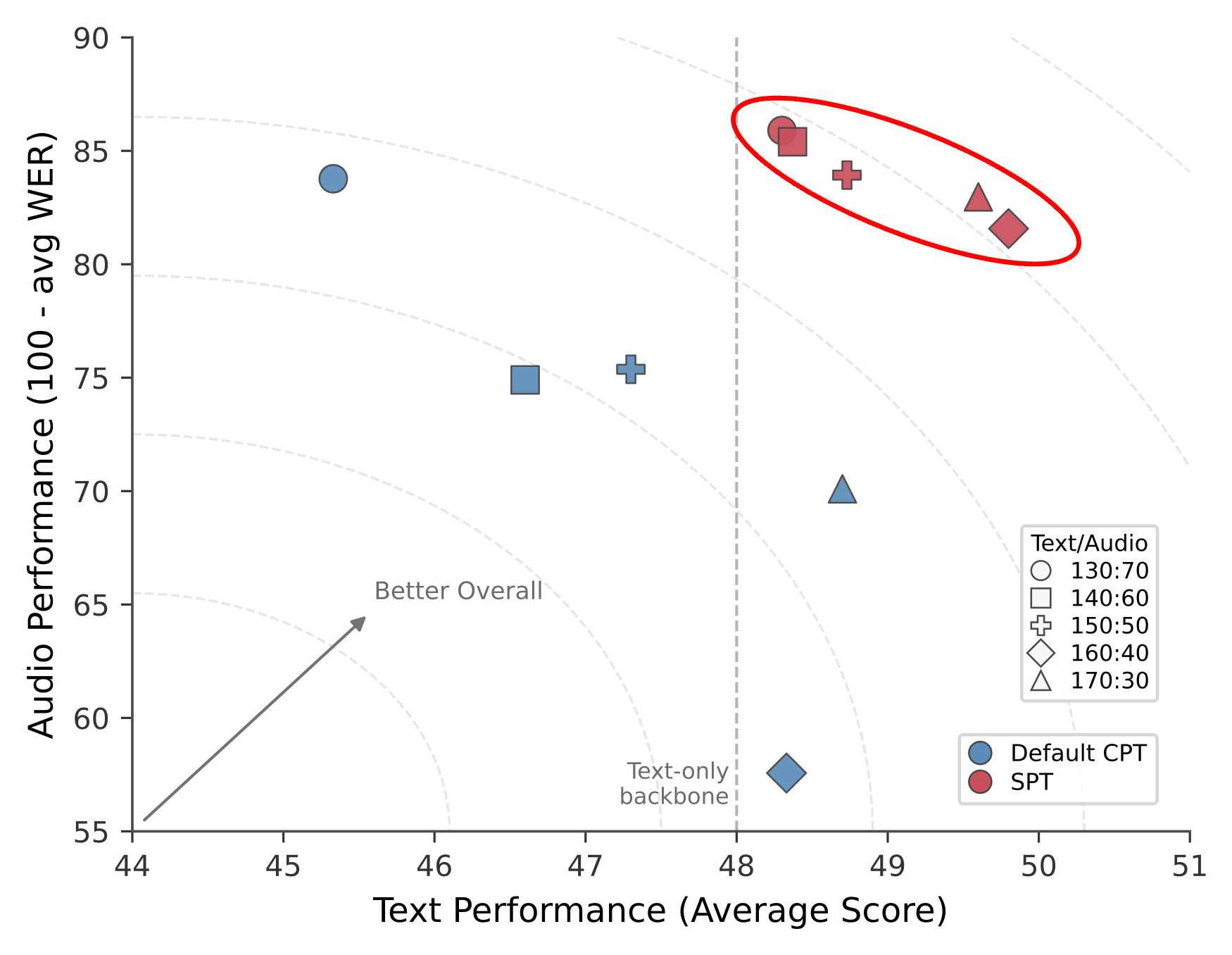}
    \caption{67$\times$ text tokens per parameter}
    \label{fig:backbone_over}
\end{subfigure}
\hfill
\begin{subfigure}[t]{0.32\textwidth}
    \centering
    \includegraphics[width=\linewidth]{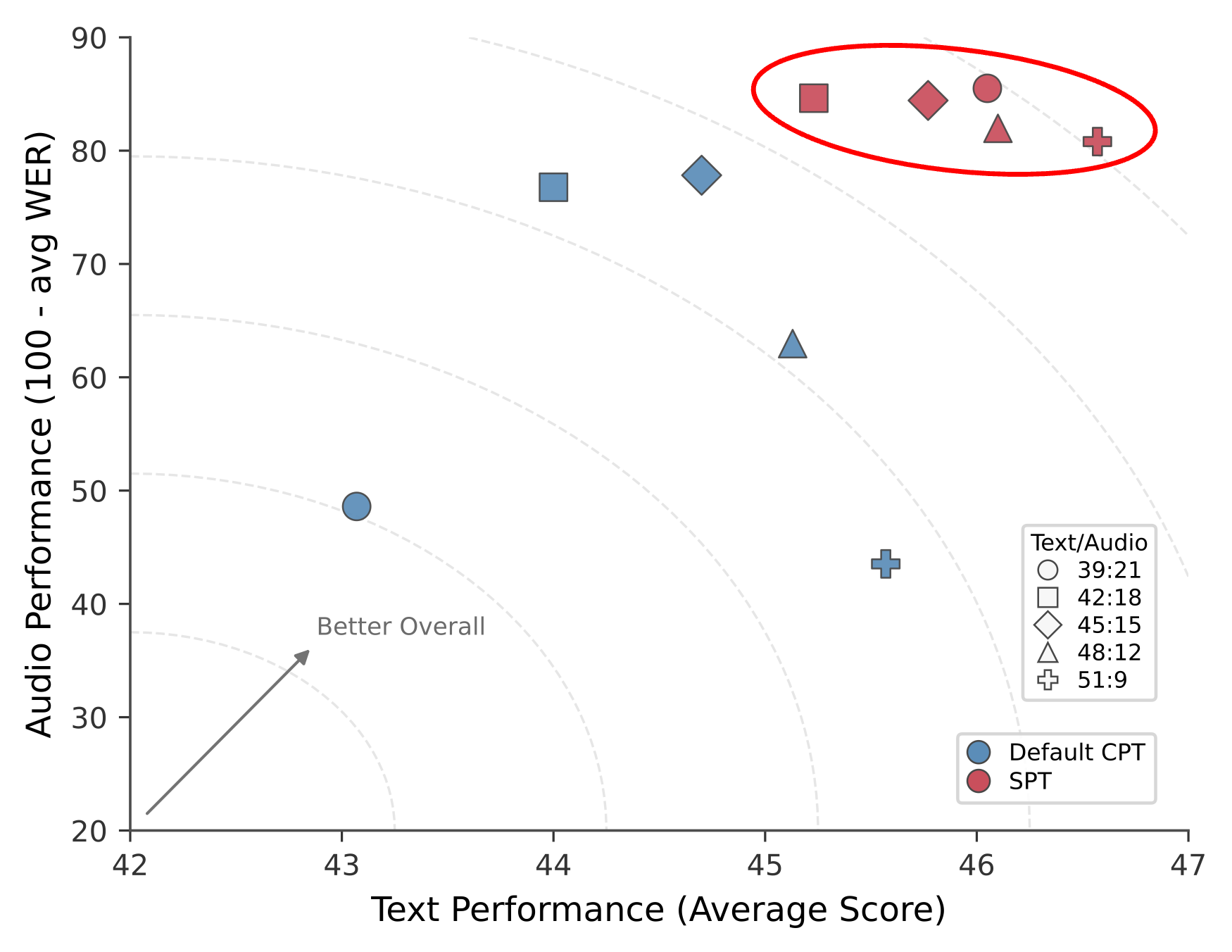}
    \caption{20$\times$ text tokens per parameter (Chinchilla)}
    \label{fig:backbone_chinchilla}
\end{subfigure}
\hfill
\begin{subfigure}[t]{0.32\textwidth}
    \centering
    \includegraphics[width=\linewidth]{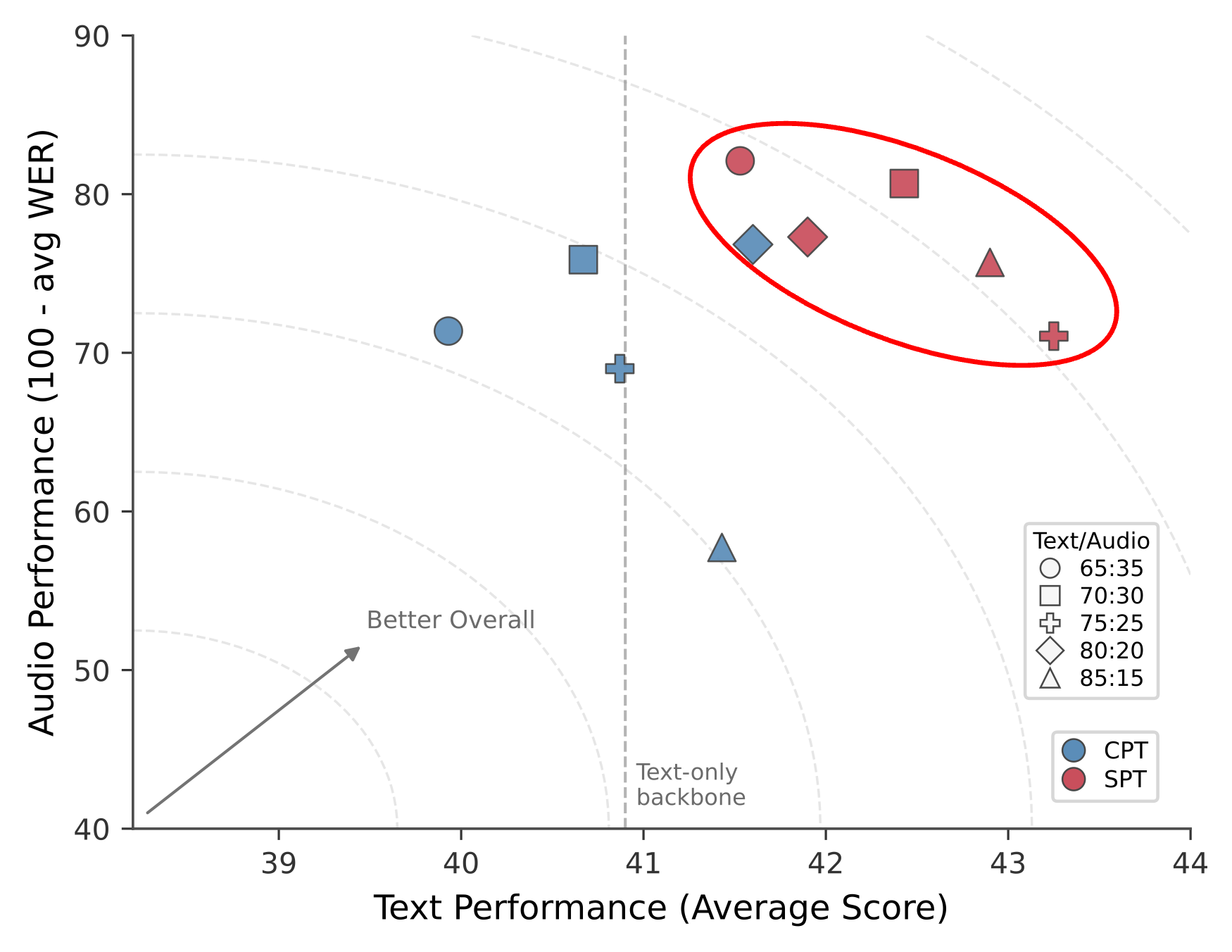}
    \caption{0.5B model}
    \label{fig:backbone_small}
\end{subfigure}

\caption{Text--audio trade-offs between text-first CPT and SPT under different training budgets and model scales: (a) 1.5B model with a 200B-token budget, (b) 1.5B model with a 60B-token budget, and (c) 0.5B model with a 100B-token budget. Each point represents the mean performance across three random seeds at a different cumulative text--audio allocation. Blue markers denote CPT, red markers denote SPT, dashed vertical lines indicate text-only baselines, and red ellipses highlight the SPT region for visual clarity.}
\label{fig:robustness_backbone}
\end{figure*}

Figure~\ref{fig:backbone_over} compares how CPT and SPT affect the final text--audio trade-off.
In this experiment, we limit the end-to-end training budget to 200B tokens.
Text-first CPT first trains a text-only backbone for 100B tokens and then uses the remaining 100B tokens for CPT on a text–audio mixture.
For our 1.5B-parameter model, this backbone pretraining corresponds to approximately 67$\times$ text tokens per parameter.
In contrast, SPT trains on text and audio together from the beginning for the full 200B-token budget.
Here, \(T_s\) and \(A_s\) denote the numbers of text-only and paired ASR-sequence tokens used during from-scratch pretraining. In text-first CPT, only \(T_s\) is used to train the text-only backbone, whereas SPT uses both \(T_s\) and \(A_s\). \(T_c\) and \(A_c\) denote the corresponding token counts used during the subsequent CPT stage.
Text-first CPT starts from a \(\mathrm{T}_{s}(100\mathrm{B})\) backbone, and we vary the \(\mathrm{T}_{c}\text{:}\mathrm{A}_{c}\) ratio within the 100B-token CPT stage from 3:7 to 7:3.
For each CPT configuration, we construct an SPT counterpart with the same cumulative text and audio token counts.
For example, \(\mathrm{T}_{s}(100\mathrm{B})+\mathrm{T}_{c}(30\mathrm{B})\mathrm{A}_{c}(70\mathrm{B})\) is compared with \(\mathrm{T}_{s}(130\mathrm{B})\mathrm{A}_{s}(70\mathrm{B})\).
Consequently, the cumulative text--audio allocations range from \(13:7\) to \(17:3\) for both training strategies.

The results show that starting from a strong text model does not guarantee a strong final text--audio trade-off.
Text-first CPT struggles to form a consistent text--audio trade-off across different allocations after audio is introduced.
Although it can preserve some of the initial text capability, it has difficulty integrating audio while maintaining balanced performance across the two modalities.

By contrast, SPT achieves a better balance between text and audio performance, consistent with the hypothesis that exposing the model to both modalities from the beginning facilitates joint adaptation.
Under the same 200B-token end-to-end training budget, SPT models lie on a better text--audio frontier than text-first CPT models.
The results indicate that the final text–audio trade-off depends on training order even when CPT starts from a strong text backbone.

Beyond the mean text--audio trade-off, we observe a substantial difference in performance variability across random seeds. Table~\ref{tab:seed_robustness} reports the mean and standard deviation of text and audio performance under the same 200B-token end-to-end training budget. While both Default CPT and SPT exhibit relatively small variability in text performance, Default CPT shows larger variability in audio performance, with standard deviations ranging from 1.96 to 12.76, compared with 0.70 to 2.51 for SPT. These results suggest that joint pretraining from scratch provides not only a better overall text--audio trade-off but also more consistent audio performance across random seeds. We further examine whether transition-specific optimization can mitigate this variability in Section~\ref{sec:lr_robustness}.

\subsection{Robustness Across Training Budgets and Model Scales}
\label{sec:budget_scale_robustness}

\paragraph{Different training budgets.}
Figure~\ref{fig:backbone_chinchilla} shows that the advantage of SPT persists with a less heavily pretrained text backbone.
For our 1.5B model, 30B tokens of text-only pretraining correspond to \(20\times\) tokens per parameter, following the Chinchilla-style compute-optimal ratio~\citep{chinchilla}.
We therefore consider a 60B-token end-to-end training budget: text-first CPT uses 30B tokens for text-only backbone pretraining and performs text--audio CPT for the remaining 30B tokens, whereas SPT trains jointly for the full 60B tokens.
We vary the text--audio mixture ratio and compare the resulting trade-offs.

\paragraph{Smaller model scale.}
Figure~\ref{fig:backbone_small} shows that the same trend persists at a smaller model scale.
We repeat the comparison with a smaller model that follows the Qwen2.5-0.5B architecture\footnote{https://huggingface.co/Qwen/Qwen2.5-0.5B}.
Text-first CPT starts from a 50B-token text backbone and is followed by a 50B-token CPT stage, while SPT trains jointly for the same 100B-token end-to-end training budget.
We again vary the text--audio mixture ratio and compare the final text--audio trade-off.

Together, these results suggest that the CPT--SPT difference is neither specific to the heavily pretrained \(67\times\) text backbone nor to the 1.5B model scale.

\begin{figure}[t]
    \centering

    \begin{subfigure}[t]{0.31\linewidth}
        \centering
        \includegraphics[width=\linewidth]
        {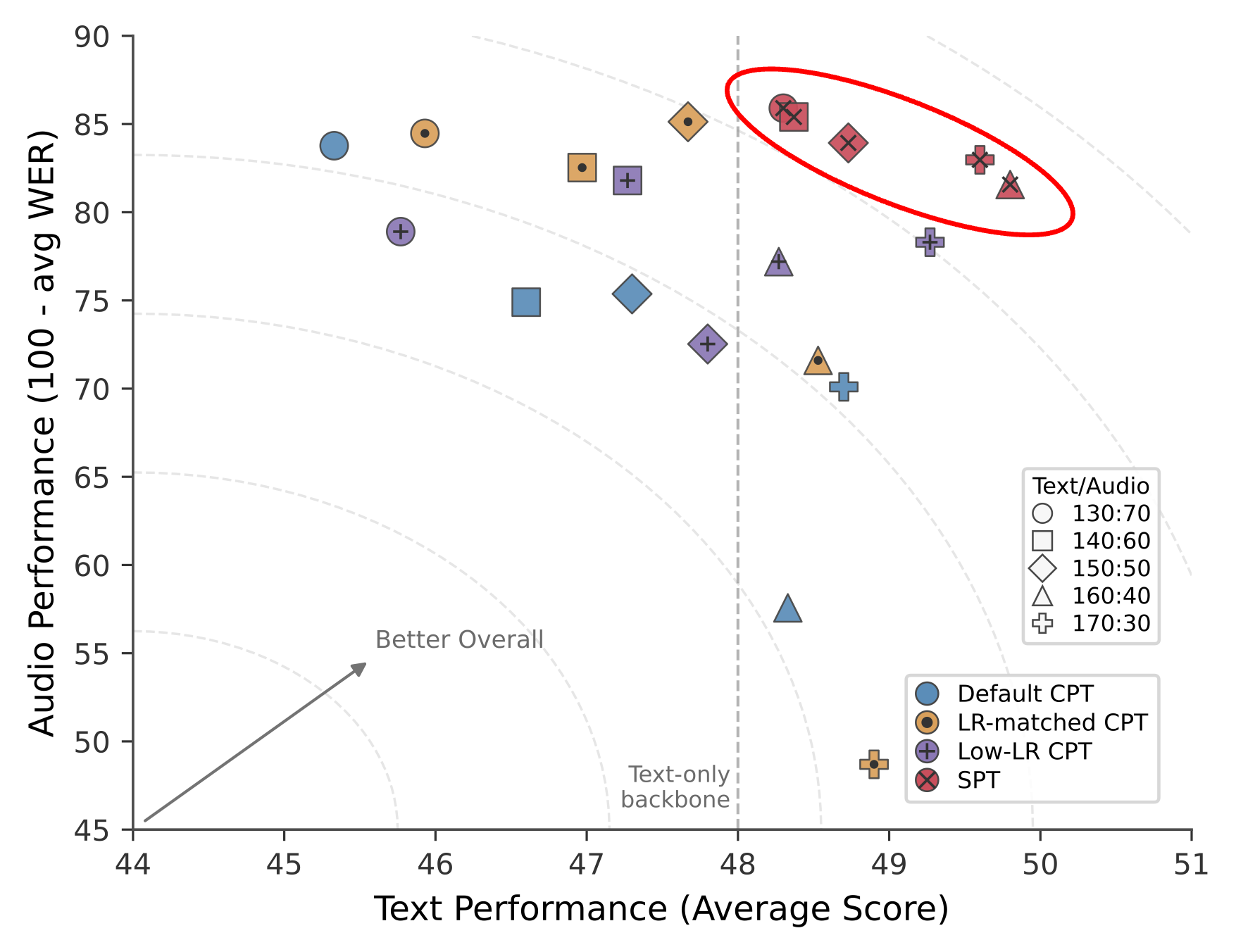}
        \caption{67$\times$ tokens per parameter.}
        \label{fig:optimizer_robustness_67x}
    \end{subfigure}
    \hfill
    \begin{subfigure}[t]{0.31\linewidth}
        \centering
        \includegraphics[width=\linewidth]
        {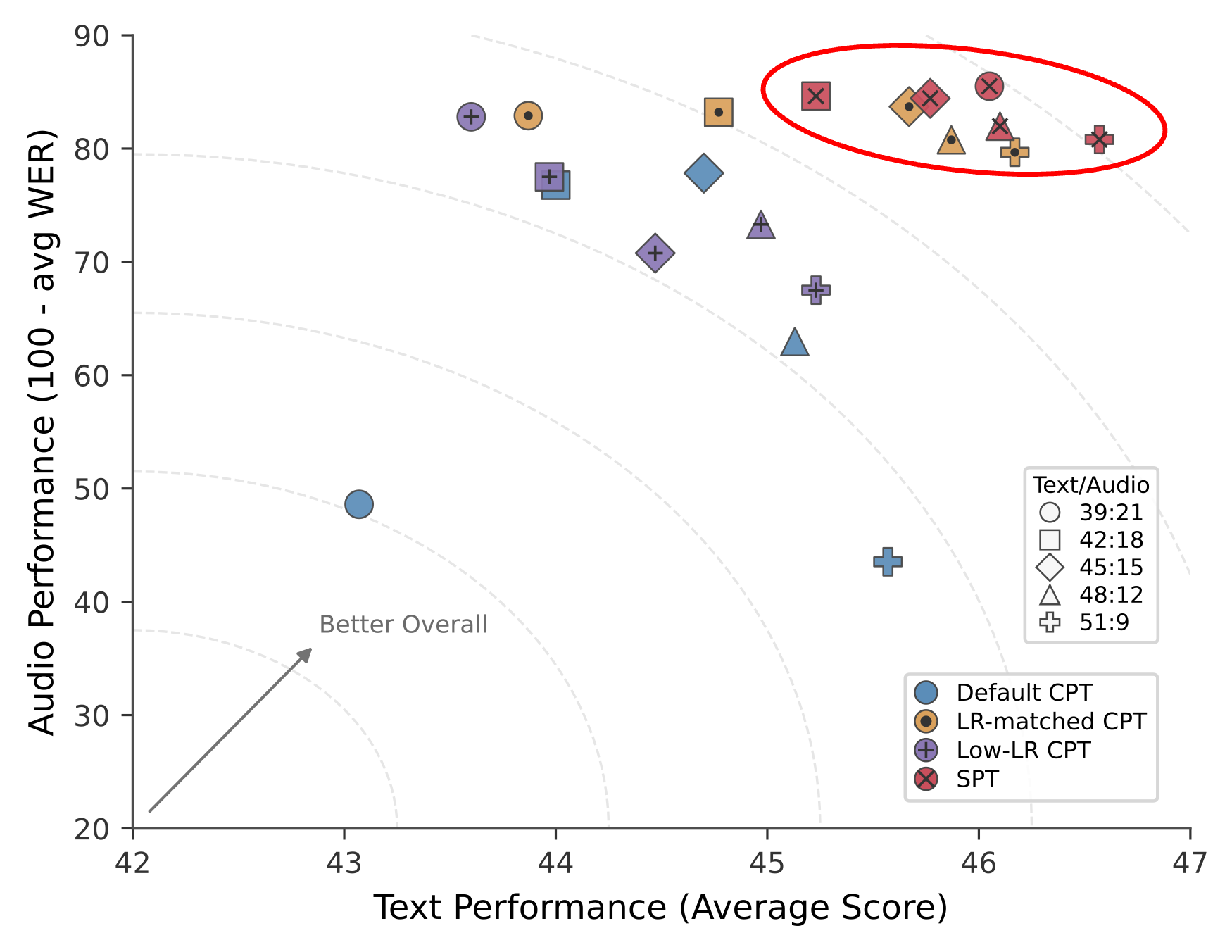}
        \caption{20$\times$ tokens per parameter (Chinchilla).}
        \label{fig:optimizer_robustness_20x}
    \end{subfigure}
    \hspace{0.03\linewidth}
    \begin{subfigure}[t]{0.31\linewidth}
        \centering
        \includegraphics[width=\linewidth]
        {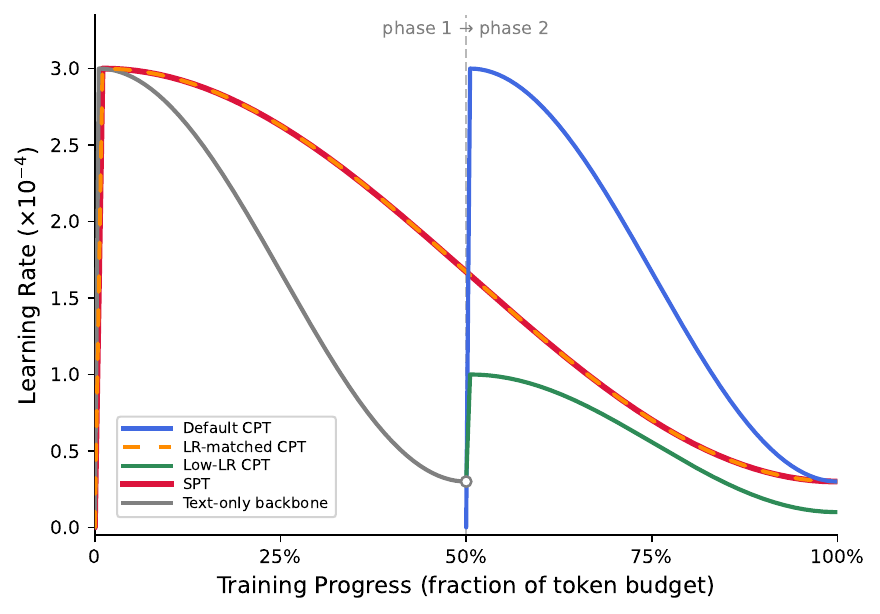}
        \caption{Learning-rate schedules.}
        \label{fig:optimizer_robustness_schedules}
    \end{subfigure}

    \caption{Sensitivity to the learning-rate schedule at the CPT transition under (a) a 200B-token end-to-end budget and (b) a 60B-token end-to-end budget. Transition tuning generally improves the CPT trade-off, although its effectiveness varies across text--audio allocations. SPT generally achieves a favorable text--audio balance without transition-specific tuning. Each performance point represents the mean across three random seeds. (c) Learning-rate schedules for Default CPT, LR-Matched CPT, Low-LR CPT, and SPT.}
    \label{fig:optimizer_robustness}
\end{figure}

\subsection{Sensitivity to the Optimization Strategy at the CPT Transition}
\label{sec:lr_robustness}

In our default training setup (Appendix~\ref{app:training_details}), CPT treats text--audio adaptation as a new training stage following text-only pretraining. Because this stage introduces the audio-side objective together with newly initialized audio-token embeddings, we reinitialize the optimizer and restart the learning-rate schedule used for backbone pretraining. In contrast, SPT is trained continuously with a single optimizer state and learning-rate schedule throughout training. We therefore examine how these transition-specific optimization settings affect the CPT--SPT comparison.

We vary the CPT transition strategy across both backbone settings and compare Default CPT with two variants. As illustrated in Figure~\ref{fig:optimizer_robustness_schedules}, LR-matched CPT preserves the optimizer state and training iteration from text-only pretraining and continues along the corresponding SPT learning-rate trajectory. Low-LR CPT instead reinitializes the optimizer and restarts the schedule with a peak learning rate reduced to one-third of the default value, from \(3\times10^{-4}\) to \(1\times10^{-4}\). Apart from these transition-specific choices, all other settings are unchanged.

As shown in Figure~\ref{fig:optimizer_robustness_67x} and~\ref{fig:optimizer_robustness_20x}, transition tuning generally improves the CPT trade-off across both backbone settings, although its effectiveness varies across training budgets and text--audio allocations. LR-Matched CPT substantially narrows the gap with SPT in the 60B-token setting, whereas neither transition strategy consistently provides the best CPT trade-off in the 200B-token setting. Nevertheless, SPT generally maintains a favorable text--audio trade-off without transition-specific optimization.

Transition tuning also affects the stability of CPT. As shown in Table~\ref{tab:seed_robustness}, although transition tuning can reduce audio performance variability across random seeds, neither CPT transition strategy consistently improves stability across all allocations. In the 200B-token setting, SPT achieves higher mean text performance than all three CPT variants at every evaluated allocation and higher mean audio performance at four of the five allocations, while maintaining relatively low audio variability. These results highlight the sensitivity of CPT to transition-specific optimization in terms of both performance and stability.

Importantly, an effective transition strategy is not known a priori and may require stage-specific hyperparameter search, introducing additional tuning and computational cost. In contrast, SPT uses a single optimizer state and learning-rate schedule throughout training without such transition-specific search. We also do not separately optimize the SPT training schedule, leaving open the possibility of further gains through additional optimization tuning.

\subsection{Effect of Earlier Joint Training}
\label{sec:sensitibity_backbone}

To examine sensitivity to the modality-introduction schedule, we shorten CPT's text-only stage from 30B to 15B tokens and extend the mixed stage from 30B to 45B tokens, keeping the total 60B-token budget and cumulative text--audio allocations unchanged. Both CPT configurations use the Default CPT transition strategy.

As shown in Figure~\ref{fig:text_only_pretraining_duration}, introducing joint text--audio training earlier improves both mean text and audio performance at every evaluated allocation, substantially narrowing the gap with SPT.
SPT, which jointly optimizes both objectives from the beginning, achieves higher mean text performance at all five allocations and higher mean audio performance at three.
At 39:21 and 48:12, the 15B-prefix CPT achieves slightly higher mean audio performance but lower mean text performance.
These results suggest that allowing both objectives to shape the model earlier during pretraining supports a better text--audio trade-off, even when the cumulative modality allocations remain unchanged.

\subsection{Text Preservation Under Fixed-Ratio CPT Scaling}
\label{sec:cpt_mixture_ratio}

\begin{figure}[t]
    \centering

    \begin{minipage}[t]{0.32\columnwidth}
        \centering
        \includegraphics[width=\linewidth]{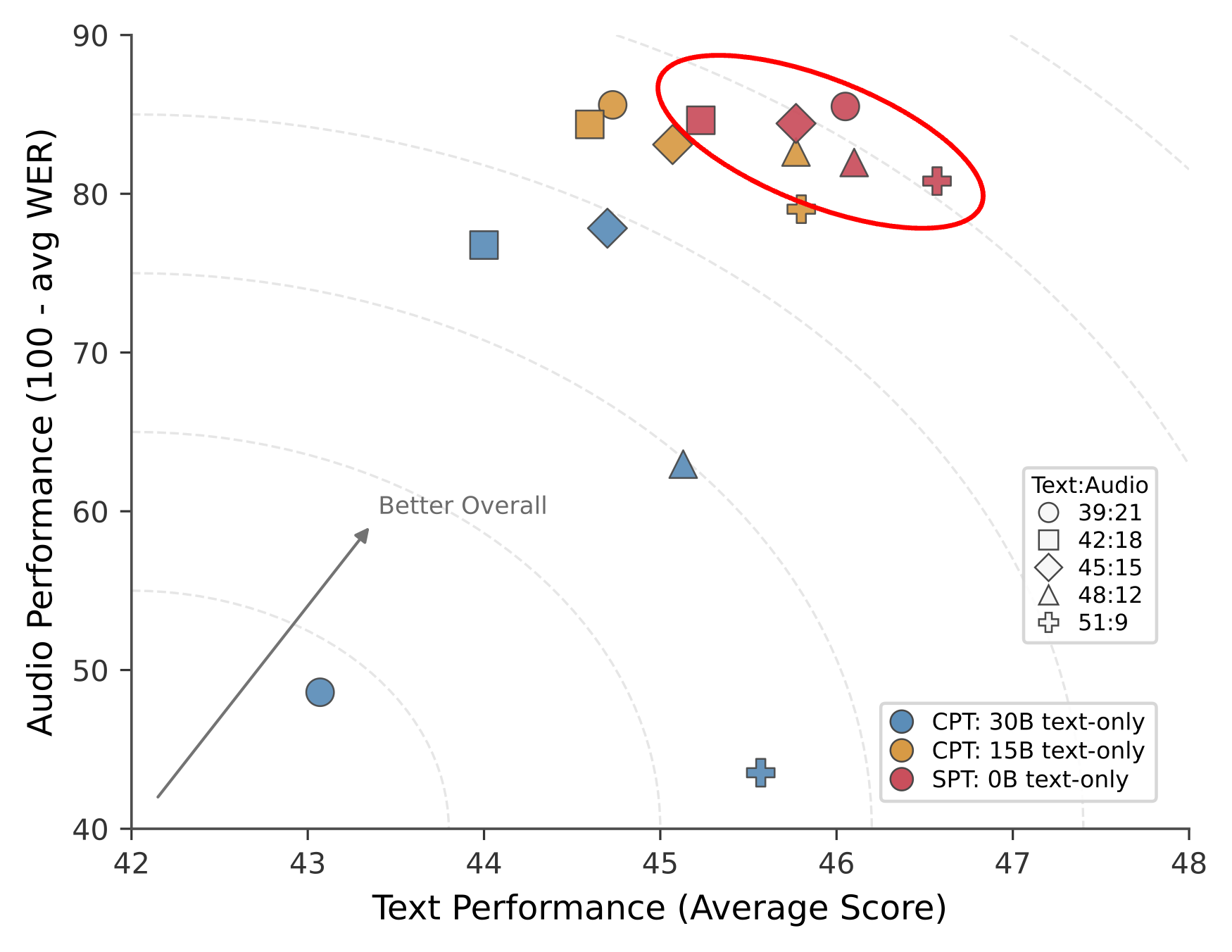}
        \captionof{figure}{
            Effect of text-only pretraining duration on the text--audio trade-off under a fixed 60B-token budget.
        }
        \label{fig:text_only_pretraining_duration}
    \end{minipage}
    \hfill
    \begin{minipage}[t]{0.32\columnwidth}
        \centering
        \includegraphics[width=\linewidth]{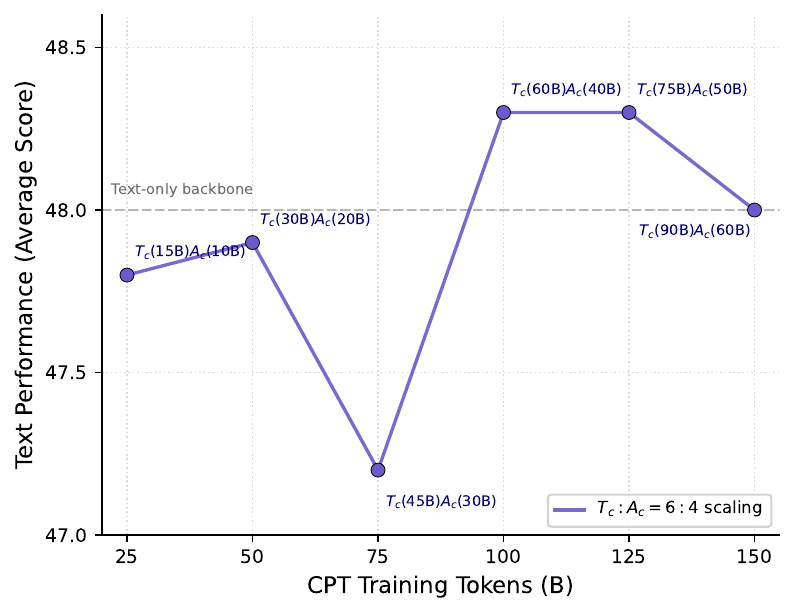}
        \captionof{figure}{
            Text preservation as the CPT-stage budget scales at a fixed $T_c\text{:}A_c=6\text{:}4$ ratio.
        }
        \label{fig:text_cpt_ratio_for_text}
    \end{minipage}
    \hfill
    \begin{minipage}[t]{0.32\columnwidth}
        \centering
        \includegraphics[width=\linewidth]{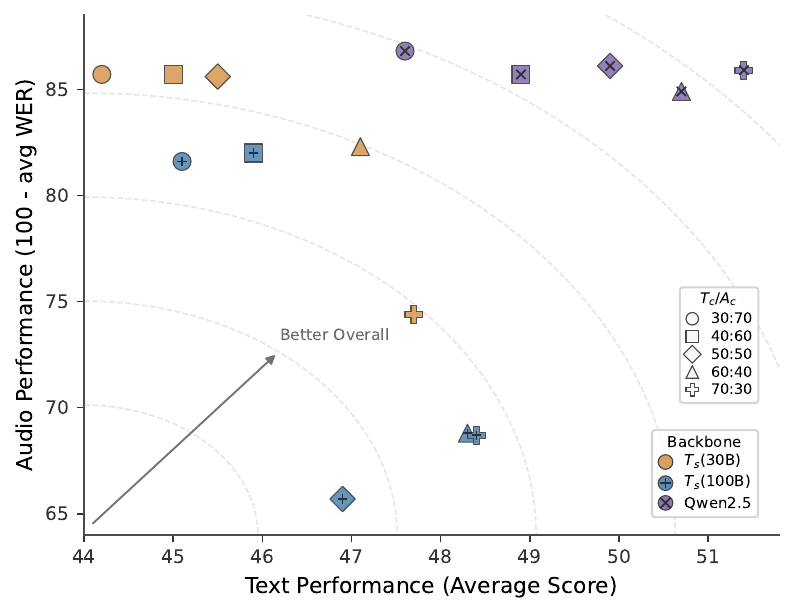}
        \captionof{figure}{
            CPT text--audio trade-offs across \(T_s(30B)\), \(T_s(100B)\), and Qwen2.5 backbones.
        }
        \label{fig:backbone_effect}
    \end{minipage}

    \vspace{-2mm}
\end{figure}

Prior work~\citep{cptratio} shows that text replay mitigates catastrophic forgetting during sequential speech adaptation. We examine how text performance changes as the CPT-stage budget scales under a fixed \(\mathrm{T}_{c}\text{:}\mathrm{A}_{c}\) ratio. Motivated by Figure~\ref{fig:backbone_over}, where \(\mathrm{T}_{c}\text{:}\mathrm{A}_{c}=6\text{:}4\) provides a representative text-preserving configuration, we use this ratio as a controlled setting. As shown in Figure~\ref{fig:text_cpt_ratio_for_text}, text performance remains close to that of the text-only backbone across the evaluated CPT-stage scales, although the trajectory is not strictly monotonic. We do not interpret 6:4 as an optimal or minimum replay ratio, since the required balance may depend on the model, data distribution, tokenizer, and training recipe. 
Rather, the result shows that allocating 60\% of the CPT-stage budget to text replay can preserve text performance during audio adaptation. This highlights a potential inefficiency of the text-first curriculum: part of the mixed-stage budget is allocated to preserving text capability established during backbone pretraining, whereas SPT develops text and audio capabilities jointly from the beginning. This interpretation concerns the role of text training within each curriculum, rather than a difference in total audio exposure. Because cumulative modality allocations are matched, replay consuming budget alone does not establish a causal explanation for the observed performance gap.

\begin{table}[t]
\centering
\small
\setlength{\tabcolsep}{4.5pt}
\renewcommand{\arraystretch}{1.05}
\caption{Text and audio performance across three random seeds under the 200B-token end-to-end training budget. Results are reported as mean $\pm$ standard deviation for different cumulative text--audio allocations and CPT transition strategies.}
\label{tab:seed_robustness}

\resizebox{\columnwidth}{!}{%
\begin{tabular}{
    r@{:}l
    r@{\,$\pm$\,}l
    r@{\,$\pm$\,}l
    r@{\,$\pm$\,}l
    r@{\,$\pm$\,}l
    r@{\,$\pm$\,}l
    r@{\,$\pm$\,}l
    r@{\,$\boldsymbol{\pm}$\,}l
    r@{\,$\pm$\,}l
}
\toprule
\multicolumn{2}{c}{}
& \multicolumn{4}{c}{Default CPT}
& \multicolumn{4}{c}{LR-Matched CPT}
& \multicolumn{4}{c}{Low-LR CPT}
& \multicolumn{4}{c}{SPT}
\\
\cmidrule(lr){3-6}
\cmidrule(lr){7-10}
\cmidrule(lr){11-14}
\cmidrule(lr){15-18}

\multicolumn{2}{c}{Text:Audio}
& \multicolumn{2}{c}{Text}
& \multicolumn{2}{c}{Audio}
& \multicolumn{2}{c}{Text}
& \multicolumn{2}{c}{Audio}
& \multicolumn{2}{c}{Text}
& \multicolumn{2}{c}{Audio}
& \multicolumn{2}{c}{Text}
& \multicolumn{2}{c}{Audio}
\\
\midrule

130 & 70
& 45.33 & 0.25
& 83.77 & 1.96
& 45.93 & 0.15
& 84.47 & 2.84
& 45.77 & 0.81
& 78.90 & 0.90
& $\mathbf{48.30}$ & $\mathbf{0.60}$
& \multicolumn{2}{c}{$\mathbf{85.90}\,\boldsymbol{\pm}\,\mathbf{1.15}$}
\\

140 & 60
& 46.60 & 0.62
& 74.90 & 8.09
& 46.97 & 0.55
& 82.53 & 3.46
& 47.27 & 0.15
& 81.80 & 1.61
& $\mathbf{48.37}$ & $\mathbf{0.32}$
& \multicolumn{2}{c}{$\mathbf{85.40}\,\boldsymbol{\pm}\,\mathbf{0.70}$}
\\

150 & 50
& 47.30 & 0.46
& 75.37 & 8.89
& 47.67 & 0.45
& \multicolumn{2}{c}{$\mathbf{85.13}\,\boldsymbol{\pm}\,\mathbf{0.70}$}
& 47.80 & 0.36
& 72.53 & 16.23
& $\mathbf{48.73}$ & $\mathbf{0.42}$
& 83.93 & 2.20
\\

160 & 40
& 48.33 & 0.35
& 57.57 & 12.76
& 48.53 & 0.29
& 71.60 & 9.14
& 48.27 & 0.32
& 77.20 & 3.22
& $\mathbf{49.80}$ & $\mathbf{0.26}$
& \multicolumn{2}{c}{$\mathbf{81.57}\,\boldsymbol{\pm}\,\mathbf{2.51}$}
\\

170 & 30
& 48.70 & 0.36
& 70.10 & 6.32
& 48.90 & 0.44
& 48.70 & 23.80
& 49.27 & 0.42
& 78.30 & 2.27
& $\mathbf{49.60}$ & $\mathbf{0.30}$
& \multicolumn{2}{c}{$\mathbf{82.97}\,\boldsymbol{\pm}\,\mathbf{0.93}$}
\\

\bottomrule
\end{tabular}%
}
\end{table}

\begin{figure}[t]
    \centering

    \begin{subfigure}[t]{0.35\columnwidth}
        \centering
        \includegraphics[width=\linewidth]{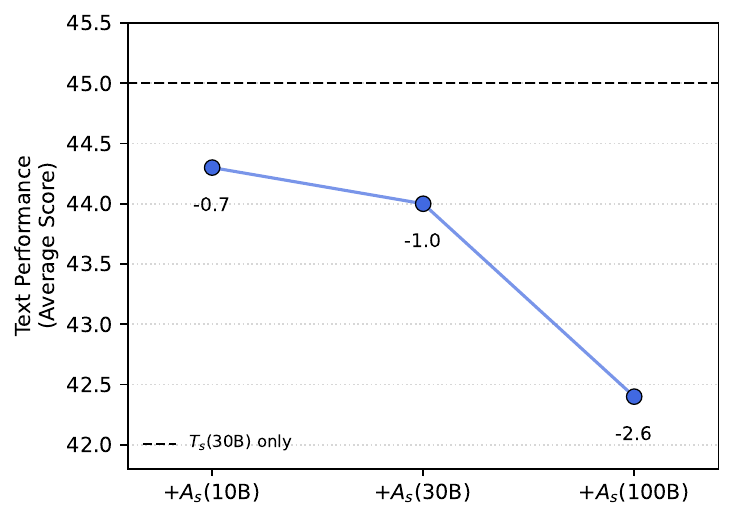}
        \caption{Adding $A_{\mathrm{s}}$ to $T_{\mathrm{s}}$}
        \label{fig:cross_modal_interference_text}
    \end{subfigure}
    \hspace{0.02\columnwidth}
    \begin{subfigure}[t]{0.35\columnwidth}
        \centering
        \includegraphics[width=\linewidth]{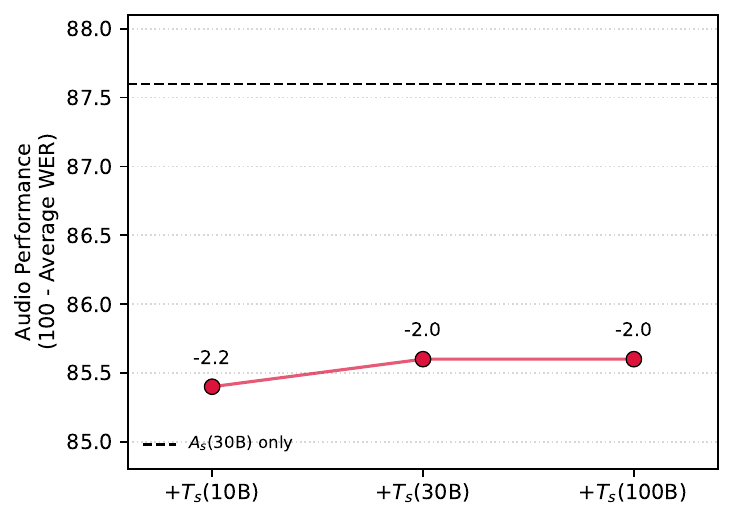}
        \caption{Adding $T_{\mathrm{s}}$ to $A_{\mathrm{s}}$}
        \label{fig:cross_modal_interference_audio}
    \end{subfigure}

    \caption{
    Cross-modal interference under SPT.
    We fix one modality at 30B tokens and add the other at different scales.
    Dashed lines denote the corresponding single-modality baselines, and the numbers indicate performance changes relative to them.
    Adding audio reduces text performance, while adding text reduces audio performance.
    }
    \label{fig:text_audio_interference}
\end{figure}

\subsection{Effect of Text Pretraining Scale on CPT}
\label{sec:backbone_effect}

Text-first CPT assumes that additional text-only pretraining provides a better initialization for LALM training. To test this assumption, we compare our \(\mathrm{T}_{s}(30\mathrm{B})\) and \(\mathrm{T}_{s}(100\mathrm{B})\) backbones, which share the same architecture, text distribution, and training recipe, together with the released Qwen2.5 checkpoint as a practical initialization. For each backbone, we fix the CPT-stage budget to 100B tokens and vary \(\mathrm{T}_{c}\text{:}\mathrm{A}_{c}\) from \(3\text{:}7\) to \(7\text{:}3\). The in-domain backbones use the same text distribution as CPT replay, whereas Qwen2.5 uses a different pretraining distribution and recipe.

Figure~\ref{fig:backbone_effect} shows that the \(\mathrm{T}_{s}(100\mathrm{B})\) backbone retains stronger text performance than \(\mathrm{T}_{s}(30\mathrm{B})\), but does not consistently achieve better audio performance or a stronger text--audio frontier. Local measurements provide a possible explanation. The replay-text gradients of both backbones are below measurement resolution, so residual text gradients do not explain the CPT difference. However, \(\mathrm{T}_{s}(100\mathrm{B})\) has higher text-side curvature along the audio-gradient direction, indicating a larger local text-loss penalty under the quadratic model in Appendix~\ref{sec:cpt_local_analysis}. We treat this as a local diagnostic rather than a complete explanation; detailed measurements are provided in Appendix~\ref{app:backbone_local_analysis}.

Qwen2.5 forms a smoother and stronger frontier while exhibiting a non-negligible replay-text gradient and lower text-side curvature along the audio-gradient direction. These results suggest that CPT effectiveness depends on the relationship between the initialization and the CPT objectives, rather than on text pretraining quantity or initial text performance alone. Because Qwen2.5 also differs in pretraining scale, data distribution, and optimization recipe, however, the comparison does not isolate the cause of its stronger frontier.
Our claims thus concern cases where the backbone must be trained, while CPT remains a practical option when a strong released checkpoint matches the desired architecture, scale, and tokenizer, although its effectiveness is difficult to predict from the checkpoint alone.

\subsection{Cross-Modal Interference Under SPT}
\label{sec:scratch_interference}

SPT uses both modalities from the beginning of training. Therefore, audio data may help text modeling, or text data may help audio modeling. To test this possibility, we fix one modality at 30B tokens and measure how the performance of that modality changes when the other modality is added.

Figure~\ref{fig:text_audio_interference} shows that positive transfer is not clearly observed in either direction. In the text-side experiment, we keep text training fixed at 30B tokens and add audio training at different scales. This decreases text performance. In the audio-side experiment, we keep audio training fixed at 30B tokens and add text training at different scales. This also decreases audio performance.

These results suggest that SPT's advantage does not primarily arise from positive cross-modal transfer, since the two modalities can still interfere. Instead, SPT exposes the model to both objectives throughout representation formation, whereas CPT introduces the audio-side objective only after text-specialized representations have formed. Complementary evidence of differences in layer-wise modality organization between CPT and SPT is provided in Appendix~\ref{app:logit_lens}.

\section{Extensions Across Architectures and Tasks}
\label{sec:extensions}

We further examine whether the training-order effect generalizes across model architectures, speech-generation objectives, and downstream supervised adaptation.

\begin{figure}[t]
    \centering

    \begin{subfigure}[t]{0.35\linewidth}
        \centering
        \includegraphics[width=\linewidth]{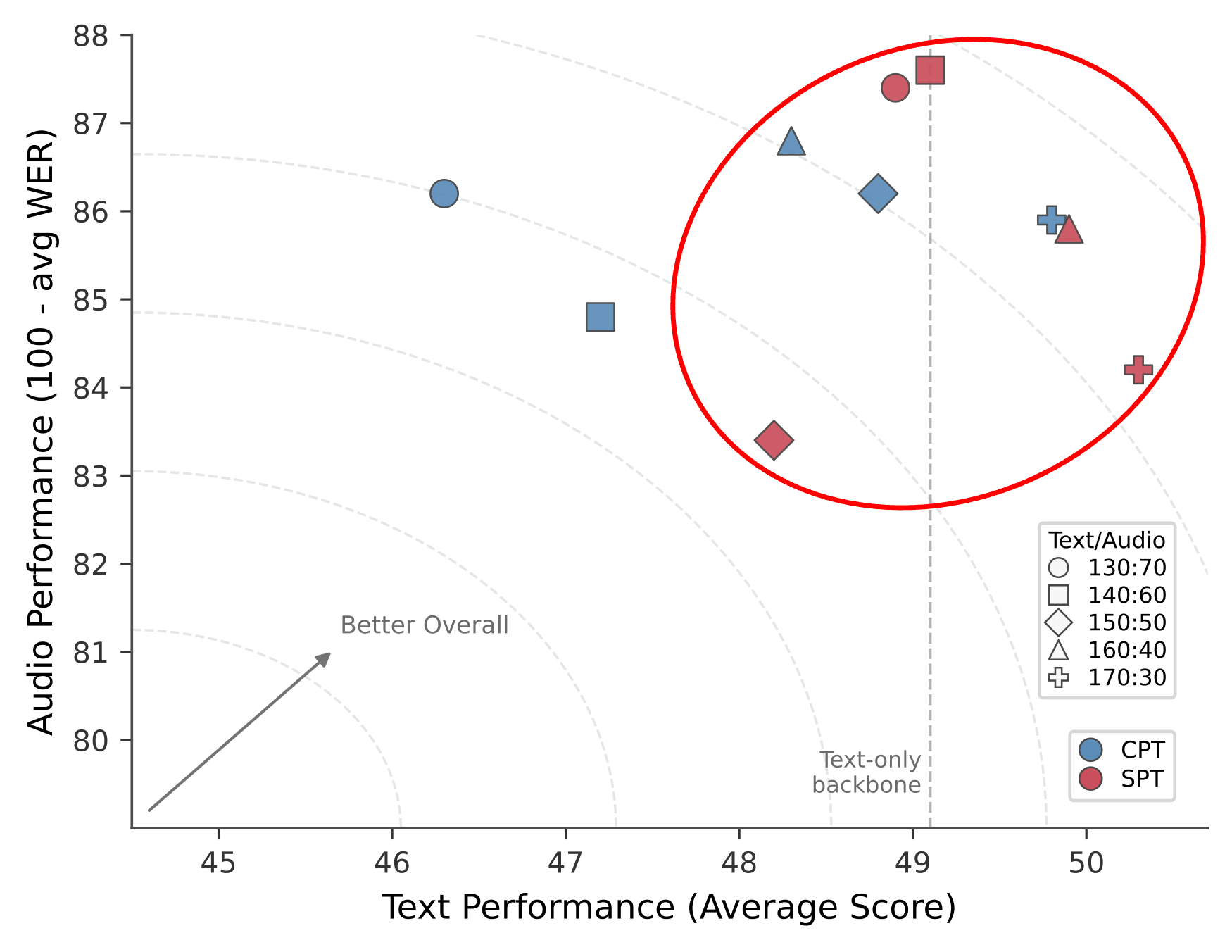}
        \caption{Text--audio trade-off with the MoE architecture.}
        \label{fig:backbone_under_moe}
    \end{subfigure}
    \hspace{0.03\linewidth}
    \begin{subfigure}[t]{0.35\linewidth}
        \centering
        \includegraphics[width=\linewidth]{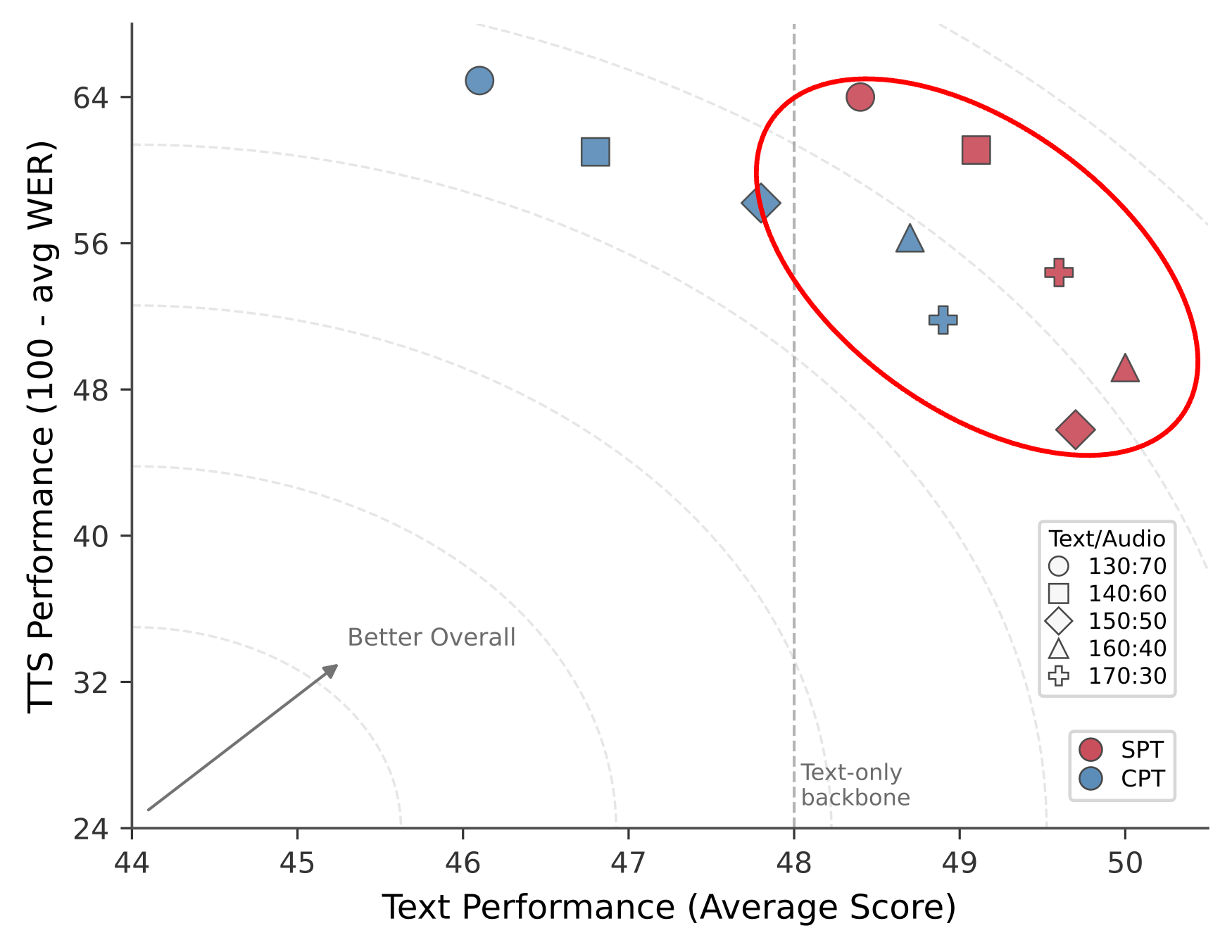}
        \caption{Text--audio trade-off with the speech-generation objective.}
        \label{fig:tts_result}
    \end{subfigure}

    \caption{
    Extensions of the training-order comparison across architectures and tasks. 
    }
    \label{fig:architecture_task_extensions}
    \vspace{-2mm}
\end{figure}

\subsection{Extension to a Mixture-of-Experts Architecture}
\label{sec:moe}
To examine whether the training-order effect is specific to dense architectures, we repeat the comparison using a Mixture-of-Experts (MoE) model~\citep{moe1,moe2} under the same tokenizer, training data, objective, token budget, and evaluation setting. The model uses 16 Transformer layers with 64 experts and top-4 routing, with approximately 5.62B total and 0.66B active parameters per token. The full configuration is provided in Table~\ref{tab:moe_config}.

Figure~\ref{fig:backbone_under_moe} shows that SPT still achieves a better balance between text and audio performance than CPT, although the gap is smaller than in the dense model. One possible explanation is that sparse expert routing allows different subsets of parameters to specialize, thereby reducing interference between modalities. 
Prior work has shown that MoE sparsification can mitigate interference between modalities in multimodal models~\citep{akbari2023alternating}, while modality-specific experts can emerge even without explicitly enforcing modality-dependent routing~\citep{mustafa2022limoe}. 
Although we do not directly analyze expert specialization in our model, the reduced CPT--SPT gap is consistent with the possibility that sparse routing partially isolates text and audio updates. SPT nevertheless retains an overall advantage, suggesting that training order still matters under the MoE architecture.

\subsection{Extension to Speech Generation}
\label{sec:tts}

We further examine whether the training-order trend observed in speech understanding extends to speech generation. We convert the same paired training data used in the main experiments into a TTS format by reversing the original ASR sequence, such that the transcript text is followed by the corresponding audio token sequence. 

For evaluation, the generated audio tokens are converted back into waveforms and transcribed using whisper-large-v3~\citep{radford2022whisper}. We compute WER between the resulting transcription and the original reference text. As in the ASR experiments, we report $100-\mathrm{WER}$ as the TTS performance score. 
Following Moshi~\citep{moshi} and Qwen2.5-Omni~\citep{qwen25omni}, our TTS extension uses WER to examine training-order effects on the intelligibility and content fidelity of generated speech, without assessing naturalness, acoustic quality, or speaker similarity.

Figure~\ref{fig:tts_result} shows the text--TTS trade-off between CPT and SPT. Text-first CPT achieves competitive TTS performance in the more audio-heavy configurations, but its TTS performance decreases as more training budget is allocated to text. In contrast, SPT maintains more stable TTS performance across the evaluated configurations and provides a better balance between text and TTS performance in the medium- and high-text-performance regions.

\begin{table}[t]
\centering
\caption{
Speech question answering performance after LibriSQA fine-tuning (P1: ROUGE-L; P2: EM). All models use the same 200B-token end-to-end training budget and final cumulative 17:3 text--audio allocation. D-CPT and LM-CPT denote Default CPT and LR-Matched CPT, respectively.}

\label{tab:sft_speechqa}
\resizebox{0.7\linewidth}{!}{%
\begin{tabular}{llrrr}
\toprule
Task & Dataset
& D-CPT-FT
& LM-CPT-FT
& SPT-FT \\
\midrule

\multirow{4}{*}{P1}
& LibriSQA P1
& 56.6 & 56.7 & \textbf{57.2} \\
& PublicSG~\citep{audiobench}
& 36.2 & \textbf{37.5} & 37.3 \\
& SLUE-SQA5~\citep{shon-etal-2023-slue}
& 14.7 & 15.8 & \textbf{16.1} \\
& SpokenSQuAD~\citep{lee2018spoken}
& 11.2 & \textbf{11.4} & \textbf{11.4} \\
\midrule

\multirow{3}{*}{P2}
& LibriSQA P2
& 57.6 & 59.9 & \textbf{67.5} \\
& CN College~\citep{hu-etal-2024-wavllm}
& 35.5 & 35.4 & \textbf{35.7} \\
& DREAM-TTS~\citep{sun-etal-2019-dream}
& 36.1 & 35.4 & \textbf{40.3} \\

\bottomrule
\end{tabular}%
}
\vspace{-0.5em}
\end{table}

\subsection{Extension to Speech Question Answering}
\label{sec:downstream_speechqa}

Finally, we test whether the difference between SPT and CPT remains after downstream supervised fine-tuning. We compare \(\mathrm{T}_{s}(100\mathrm{B})+\mathrm{T}_{c}(70\mathrm{B})\mathrm{A}_{c}(30\mathrm{B})\) and \(\mathrm{T}_{s}(170\mathrm{B})\mathrm{A}_{s}(30\mathrm{B})\), which have the same 200B-token end-to-end training budget and final 17:3 text--audio allocation. For CPT, we evaluate both Default CPT (D-CPT) and LR-Matched CPT (LM-CPT). We fine-tune all parameters of all three models on LibriSQA~\citep{librisqa} using the same training settings. For each backbone, we fine-tune separate models for Part~I (P1), an open-ended generation task, and Part~II (P2), a multiple-choice task. Further details are provided in Appendix~\ref{app:sft_speechqa_details}.

As shown in Table~\ref{tab:sft_speechqa}, SPT generally achieves better speech question answering performance than both CPT variants after identical supervised fine-tuning. SPT performs best on five of the seven evaluation sets and ties for best on one, with generally small differences on P1 and larger gains on LibriSQA P2 and DREAM-TTS. These results suggest that the advantage observed in the pretraining evaluation can carry over to downstream speech question answering, even when CPT uses a matched learning-rate schedule.

\section{Conclusion}
\label{sec:conclusion}

In this paper, we showed that text-first CPT is not always the most token-efficient recipe for discrete-token LALMs when backbone training is included in the end-to-end training budget.
Across the budget, scale, and text--audio allocation sweeps, SPT generally achieves a better text--audio balance than CPT.
SPT also exhibits more consistent audio performance across random seeds than Default CPT.
In CPT, a substantial share of the adaptation budget can be devoted to preserving existing text capability, suggesting a potential inefficiency relative to developing text and audio capabilities jointly from the beginning.
CPT can narrow the gap through transition-specific optimization and earlier audio introduction, although the effectiveness of transition tuning varies across training budgets and text--audio allocations.
The gap also becomes smaller with a Mixture-of-Experts architecture.
Nevertheless, SPT achieves a favorable text--audio balance without stage-specific tuning.
The same overall trend extends to speech generation and remains after identical supervised fine-tuning on speech question answering.
When the text backbone must be trained as part of the end-to-end training budget, our results favor SPT.
When a suitable pretrained text checkpoint is already available, however, CPT remains a practical alternative.

\section*{AI Use Statement}

Generative AI tools were used solely to provide feedback on the mathematical reasoning in Appendix~\ref{sec:local_analysis} and to improve the clarity and readability of the manuscript. All AI-assisted feedback and edits were reviewed by the authors. The authors take full responsibility for the final content of this work.

\section*{Reproducibility Statement}

We use publicly available model architectures, tokenizers, datasets, and evaluation benchmarks. The model architecture, data construction, training objectives, and evaluation protocols are described in Section~\ref{sec:experimental_setup}, with detailed training hyperparameters provided in Appendix~\ref{app:training_details} and downstream fine-tuning details in Appendix~\ref{app:sft_speechqa_details}.

\bibliography{iclr2027_conference}
\bibliographystyle{iclr2027_conference}

\clearpage
\appendix

\begin{figure}[t]
    \centering
    \includegraphics[width=0.75\linewidth]{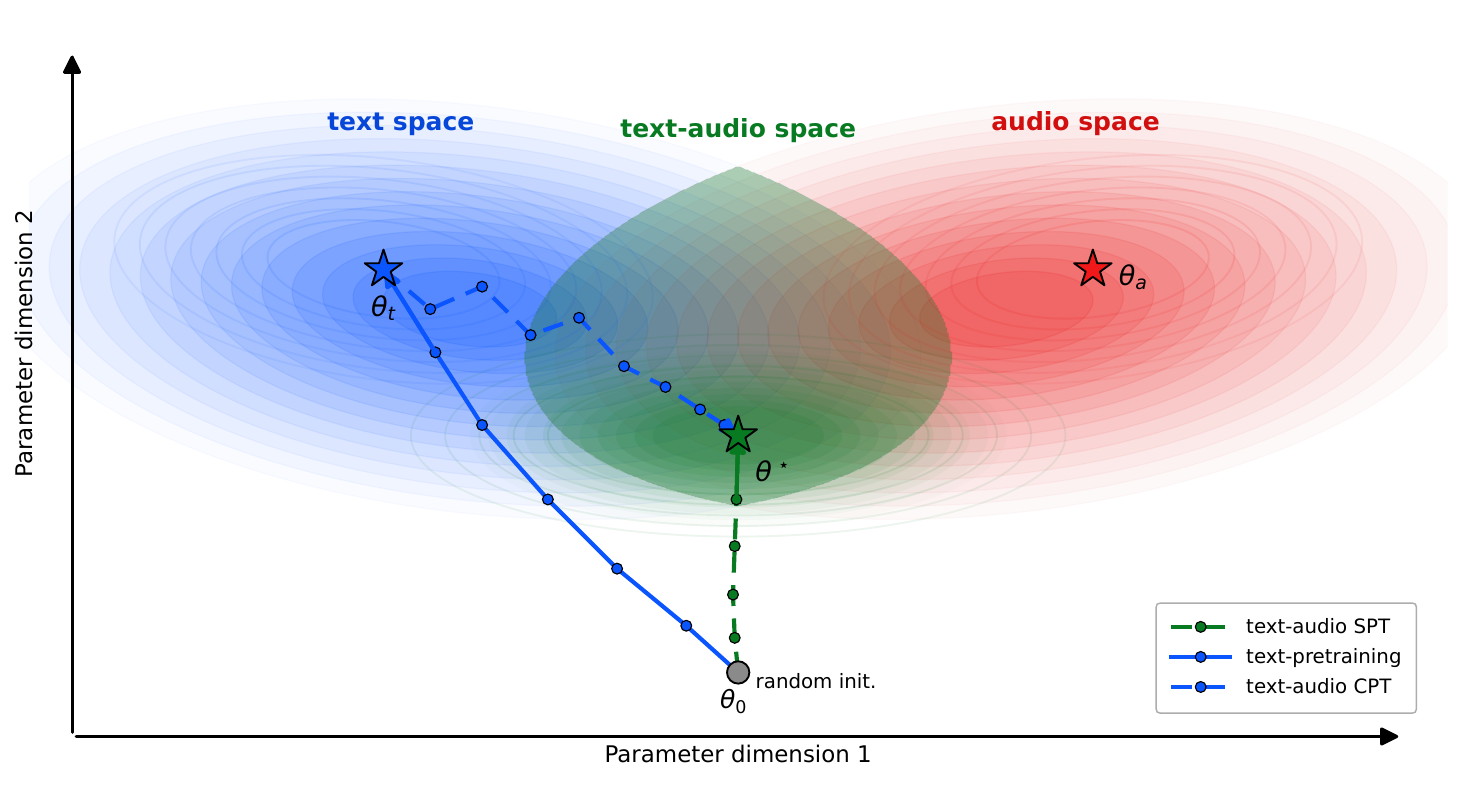}
    \caption{
    Conceptual illustration of how pretraining order may affect parameter movement under SPT and text-first CPT.
    SPT optimizes the mixed objective throughout training, whereas CPT first optimizes a text-only objective and introduces the audio-side objective later.
    The figure illustrates the hypothesis that this sequential objective change may require additional adaptation under a fixed end-to-end training budget; it does not depict measured optimization trajectories.
    }
    \label{fig:optimization_landscape}
\end{figure}

\section{Local Quadratic View of Pretraining Order}
\label{sec:local_analysis}

To isolate the effect of the expansion point, we consider an idealized local comparison in which SPT and the CPT stage are evaluated under the same mixed objective \(L_\lambda\). This analysis abstracts away the different temporal mixture schedules used in our experiments, where the two strategies are matched in cumulative token allocation rather than in stage-wise mixture ratio.

\subsection{SPT: Joint Adaptation During Representation Formation}
\label{sec:spt_local_analysis}

SPT optimizes
\[
L_\lambda^{\mathrm{SPT}}(\theta)
=
\lambda L_t(\theta)+(1-\lambda)L_a(\theta).
\]
Let \(\theta_s\) be a parameter point reached during joint text--audio training.
Using the local coordinate \(\theta=\theta_s+\delta\), both losses generally have first-order terms:
\begin{equation}
\begin{aligned}
L_t(\theta_s+\delta)
&\approx
L_t(\theta_s)
+
g_t^s{}^\top\delta
+
\frac{1}{2}\delta^\top H_t^s\delta,
\qquad
g_t^s=\nabla L_t(\theta_s),\quad
H_t^s=\nabla^2L_t(\theta_s),\\
L_a(\theta_s+\delta)
&\approx
L_a(\theta_s)
+
g_a^s{}^\top\delta
+
\frac{1}{2}\delta^\top H_a^s\delta,
\qquad
g_a^s=\nabla L_a(\theta_s),\quad
H_a^s=\nabla^2L_a(\theta_s).
\end{aligned}
\label{eq:spt_local_losses}
\end{equation}

Dropping constants independent of \(\delta\), the local quadratic surrogate is
\begin{equation}
Q_\lambda^{\mathrm{SPT}}(\delta)
=
\left[\lambda g_t^s+(1-\lambda)g_a^s\right]^\top\delta
+
\frac{1}{2}\delta^\top
\left[\lambda H_t^s+(1-\lambda)H_a^s\right]\delta .
\label{eq:spt_local_quad_objective}
\end{equation}
Assuming that the mixed Hessian is locally invertible, its stationary point is
\begin{equation}
\delta_{\mathrm{SPT}}^\star
=
-
\left[\lambda H_t^s+(1-\lambda)H_a^s\right]^{-1}
\left[\lambda g_t^s+(1-\lambda)g_a^s\right].
\label{eq:spt_local_optimum_matrix}
\end{equation}

For the direction-wise interpretation, we use a local shared-basis approximation in which the Hessians of the two objectives are approximately diagonal in the same basis.
Under the shared-basis approximation, the \(i\)-th component becomes
\begin{equation}
\delta_{\mathrm{SPT},i}^\star
=
-
\frac{
\lambda g_{t,i}^s+(1-\lambda)g_{a,i}^s
}{
\lambda h_{t,i}^s+(1-\lambda)h_{a,i}^s
}.
\label{eq:spt_local_optimum_direction}
\end{equation}

This direction-wise form shows that the local stationary displacement for SPT is jointly determined by the text-only and audio-side gradients, while its magnitude is scaled by the corresponding mixed curvature.
Thus, both objectives influence which directions are favored during joint representation formation.

\subsection{Text-first CPT: audio adaptation around a text-only solution}
\label{sec:cpt_local_analysis}

Text-first CPT starts from a text-only pretrained backbone, denoted by \(\theta_t\).
Since this backbone has already been optimized for the text-only objective, we locally treat it as approximately stationary:
\begin{equation}
\nabla L_t(\theta_t)\approx 0.
\label{eq:text_stationary}
\end{equation}
Using the local coordinate \(\theta = \theta_t + \delta\), Eq.~\ref{eq:text_stationary} removes the text first-order term, while the first-order term of the audio-side objective remains because this objective has not been optimized at \(\theta_t\).
Applying the same quadratic approximation as in Section~\ref{sec:spt_local_analysis}
to the mixed objective gives the direction-wise stationary point
\begin{equation}
\delta_{\mathrm{CPT},i}^\star
=
-
\frac{(1-\lambda)g_{a,i}}
{\lambda h_{t,i}+(1-\lambda)h_{a,i}} .
\label{eq:cpt_local_optimum_direction}
\end{equation}

Here, \(g_{a,i}\) is the audio-side gradient component, while \(h_{t,i}\) and \(h_{a,i}\) are the text-side and audio-side curvature components at \(\theta_t\), respectively.
Thus, CPT movement is driven by \(g_{a,i}\), but filtered by the mixed curvature \(\lambda h_{t,i}+(1-\lambda)h_{a,i}\).
In directions with large positive text curvature \(h_{t,i}\), the local stationary displacement induced by the audio-side objective can be smaller even when \(g_{a,i}\) is large.

This local expression describes the early stage of CPT around the text-only solution \(\theta_t\).
If the audio fraction is large, CPT may move beyond this local neighborhood, making the text gradient non-negligible again.
In that regime, text preservation and audio adaptation can directly compete, which may contribute to less stable optimization under a fixed end-to-end training budget.

~\subsection{Implications}
\label{sec:local_analysis_implication}

To isolate the effect of the expansion point, Eq.~\ref{eq:spt_local_optimum_direction} and Eq.~\ref{eq:cpt_local_optimum_direction} compare SPT and CPT under the same local mixed objective \(L_{\lambda}\) for a fixed \(\lambda\). Under this controlled approximation, the SPT stationary displacement is evaluated around a point reached during joint text--audio training, where both the text-only and audio-side gradients contribute. In contrast, the CPT stationary displacement is evaluated around an approximately text-stationary pretrained point, where first-order adaptation is driven by the audio-side gradient and filtered by the mixed curvature. This comparison isolates how delaying the introduction of the audio-side objective changes the local geometry from which adaptation begins. The full training runs also differ in their temporal mixture schedules: SPT uses a fixed mixture corresponding to the target cumulative allocation throughout training, whereas CPT first performs text-only pretraining and then uses a stage-specific mixture during the CPT stage. We therefore interpret this analysis as an idealized local view of the expansion-point effect rather than a complete model of the empirical training dynamics.

Despite this idealization, the local view suggests two potential disadvantages of CPT. First, as conceptually illustrated in Figure~\ref{fig:optimization_landscape}, CPT may require redirecting parameters from a text-only solution toward a region that better supports the mixed objective. If the audio-side fraction is large, the optimization trajectory may leave the local neighborhood of the text-only solution, causing the text-only and audio-side gradients to compete more directly. Second, part of the end-to-end training budget is spent before the audio-side objective is introduced, leaving fewer updates under the mixed objective than in SPT, where both objectives are present throughout training. We examine whether the empirical results are consistent with these hypotheses in Section~\ref{sec:results}.

\begin{table}[h]
\caption{Common training hyperparameters used across experiments.}
\label{tab:training_hparams}
\centering
\small
\begin{minipage}[t]{0.45\linewidth}
\centering
\textbf{Optimization hyperparameters}\\[0.4em]
\begin{tabular}{lc}
\toprule
Hyperparameter & Value \\
\midrule
Optimizer & AdamW \\
\(\beta_1, \beta_2\) & \(0.9, 0.95\) \\
Weight decay & \(0.1\) \\
Gradient clipping & \(1.0\) \\
Peak learning rate & \(3\times 10^{-4}\) \\
Minimum learning rate & \(3\times 10^{-5}\) \\
LR schedule & Cosine decay \\
Warmup & \(1\%\) of iterations \\
Precision & BF16 \\
Dropout & \(0.0\) \\
\bottomrule
\end{tabular}
\end{minipage}
\hspace{0.02\linewidth}
\begin{minipage}[t]{0.45\linewidth}
\centering
\textbf{Batching and infrastructure}\\[0.4em]
\begin{tabular}{lc}
\toprule
Hyperparameter & Value \\
\midrule
Sequence length & 2,048 \\
Global batch size & 256 \\
Tokens per step & 524,288 \\
Micro-batch size & 8 \\
Tensor parallelism & 1 \\
Pipeline parallelism & 1 \\
\bottomrule
\end{tabular}
\end{minipage}
\end{table}

\section{Training Details}
\label{app:training_details}

Unless otherwise noted, all experiments use the same optimization and batching settings.
We vary only the model size, data mixture, and end-to-end training budget, as described in the main text.
In our experiments, the end-to-end training budget refers to the total number of training tokens processed by the model.
When the target training budget exceeds the size of a corpus, we continue sampling from the corpus until the target budget is reached.
Table~\ref{tab:training_hparams} summarizes the shared hyperparameters.
The number of warmup iterations is approximately \(1\%\) of the iterations in each training stage.

For Default CPT, we initialize the second stage from the text-only backbone but reinitialize the optimizer and restart the learning-rate schedule.
Since text--audio adaptation introduces the audio-side objective together with newly initialized audio-token embeddings, we treat it as a new training stage and apply the same learning-rate schedule used for backbone pretraining.
In contrast, SPT is trained as a single continuous run with one optimizer state and learning-rate schedule.
Sensitivity to this stage-transition schedule is examined in Section~\ref{sec:lr_robustness}.

\section{Evaluation Benchmarks}
\subsection{Text Benchmarks}
ARC-C~\citep{arc} is the challenge split of the AI2 Reasoning Challenge, a multiple-choice question-answering benchmark built from grade-school science exam questions.
It contains questions that are not correctly answered by simple retrieval-based or word co-occurrence methods, making it a more difficult benchmark for evaluating scientific knowledge and reasoning.

HellaSwag~\citep{hellaswag} is a commonsense inference benchmark where the model must choose the most natural continuation of a given situation. It is constructed with adversarial filtering, which selects machine-generated but plausible wrong endings. As a result, the task is easy for humans but difficult for models that rely only on shallow surface patterns.

WinoGrande~\citep{winogrande} is a commonsense reasoning benchmark based on the Winograd Schema Challenge.
Each example gives a sentence with a blank and two candidate answers, and the model must choose the option that best fits the sentence.
The dataset is built at a large scale and uses adversarial filtering to reduce dataset biases, making it harder for models to solve by using simple word associations.

PIQA~\citep{piqa} is a physical commonsense reasoning benchmark that tests whether a model understands everyday interactions with the physical world.
Each example presents a goal or situation and two possible solutions, and the model must choose the more physically plausible option.
The task is designed to evaluate commonsense knowledge that is often not explicitly written in text, such as how objects are used and how physical actions work.

OpenBookQA~\citep{OpenBookQA} is a multiple-choice science question-answering benchmark modeled after open-book exams.
The model is given a question and answer choices, rather than a long supporting passage.
Thus, the task evaluates whether the model can apply elementary science knowledge and commonsense reasoning beyond simple word matching.

\subsection{Speech Benchmarks}
LibriSpeech~\citep{librispeech} is an English ASR benchmark built from public-domain audiobooks from the LibriVox project.
It contains about 1,000 hours of 16 kHz read speech, with carefully segmented and aligned transcripts.
Because it provides clean read speech and standard train/dev/test splits, it is widely used for evaluating speech recognition systems.

Common Voice~\citep{commonvoice} is a multilingual speech corpus designed for speech technology research, especially automatic speech recognition.
In this work, we use only the English subset of Common Voice.
The corpus is built through crowdsourcing, where volunteers record sentences and other users validate the transcriptions, resulting in diverse speakers, accents, and recording conditions.

MLS English~\citep{mls} is the English subset of the Multilingual LibriSpeech corpus, a large-scale speech corpus built from public-domain audiobooks.
It provides read speech with aligned transcripts and is designed for training and evaluating ASR systems at larger data scales.
Because it contains much more audiobook speech than the original LibriSpeech corpus, it is useful for measuring ASR performance in a large read-speech setting.

GigaSpeech~\citep{GigaSpeech2021} is a large-scale English ASR corpus designed for speech recognition training and evaluation.
It contains 10,000 hours of high-quality transcribed speech collected from diverse sources such as audiobooks, podcasts, and YouTube.
Because it covers both read and spontaneous speech across multiple domains, it is useful for evaluating ASR robustness beyond clean read-speech settings. 

VoxPopuli~\citep{voxpopuli} is a large-scale multilingual speech corpus built from European Parliament event recordings.
It provides transcribed speech across many European languages, and in this work we use only the English subset.
Because it contains real parliamentary speech, it is useful for evaluating ASR performance on formal but naturally recorded speech.

People's Speech~\citep{peoplespeech} is a large-scale English speech corpus designed for ASR training and evaluation.
It is collected from diverse public-domain and permissively licensed speech sources, with transcripts aligned to the audio.
Because it covers a broad range of speakers, topics, and recording conditions, it is useful for evaluating ASR robustness in diverse real-world speech settings.

\section{Local Gradient and Curvature Analysis}
\label{app:backbone_local_analysis}

We further analyze the backbone checkpoints used in Section~\ref{sec:backbone_effect} by measuring the replay-text gradient, the audio-side gradient, and the text-side curvature along the audio-gradient direction. To estimate the replay-text gradient norm, we separate the mean-gradient signal from minibatch sampling noise using 256 independently sampled minibatches. The resolution floor denotes the smallest gradient norm that can be reliably distinguished from minibatch sampling noise under this estimator. All checkpoints are evaluated on identical token batches with the replay-text loss restricted to the shared text vocabulary. For the curvature measurement, we estimate the mean audio gradient over 64 minibatches and use a symmetric finite difference in FP32.

We define the text-side curvature along the audio-gradient direction as
\[
\kappa_{t\leftarrow a}
=
\frac{g_a^\top H_t g_a}{\|g_a\|^2},
\]
where \(g_a=\nabla L_a\) and \(H_t=\nabla^2 L_t\). A larger value indicates greater replay-text curvature along the direction preferred by the audio-side objective and, under the local quadratic model, may reduce the corresponding local stationary displacement.

As shown in Table~\ref{tab:backbone_local_geometry}, the replay-text gradients of both \(\mathrm{T}_{s}(30\mathrm{B})\) and \(\mathrm{T}_{s}(100\mathrm{B})\) lie below the corresponding resolution floor, while the Qwen2.5 gradient is clearly resolved. Thus, residual replay-text gradients do not reliably distinguish the two in-domain backbones. By contrast, \(\mathrm{T}_{s}(100\mathrm{B})\) exhibits higher text-side curvature along the audio-gradient direction than \(\mathrm{T}_{s}(30\mathrm{B})\). Under the local model, this difference is qualitatively consistent with a smaller local audio-directed displacement.

Qwen2.5 has a non-negligible replay-text gradient and the lowest text-side curvature along the audio-gradient direction. These measurements are qualitatively consistent with its smoother and stronger CPT frontier, although they remain local diagnostics and do not identify which aspect of its pretraining scale, data distribution, or optimization recipe is causally responsible.

\begin{table}[t]
\centering
\small
\caption{Local gradient and curvature measurements at the backbone checkpoints under matched audio-vocabulary expansion. The replay-text gradients of the two in-domain backbones are below the measurement resolution, whereas the Qwen2.5 gradient is resolved.}
\label{tab:backbone_local_geometry}
\begin{tabular}{lcccc}
\toprule
Backbone
& \(\|\nabla L_t\|\)
& Resolution floor
& \(\|\nabla L_a\|\)
& \(\kappa_{t\leftarrow a}\) \\
\midrule
\(\mathrm{T}_{s}(30\mathrm{B})\)
& 0.107
& 0.199
& 90.5
& 1.26 \\
\(\mathrm{T}_{s}(100\mathrm{B})\)
& 0.184
& 0.285
& 80.3
& 2.10 \\
Qwen2.5
& 1.279
& 0.395
& 47.8
& 0.50 \\
\bottomrule
\end{tabular}
\end{table}

\begin{figure}[t]
    \centering
    
    \begin{subfigure}[t]{0.48\linewidth}
        \centering
        \includegraphics[width=\linewidth]{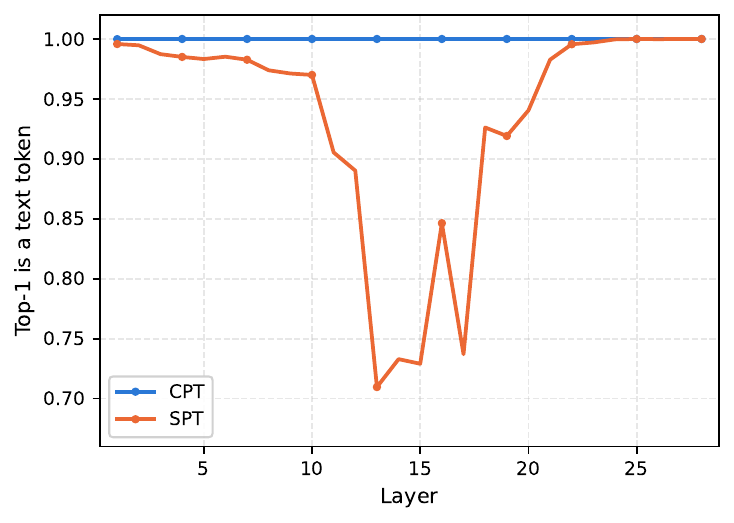}
        \caption{Transcript-text region}
        \label{fig:logit_lens_transcript}
    \end{subfigure}\hfill%
    \begin{subfigure}[t]{0.48\linewidth}
        \centering
        \includegraphics[width=\linewidth]{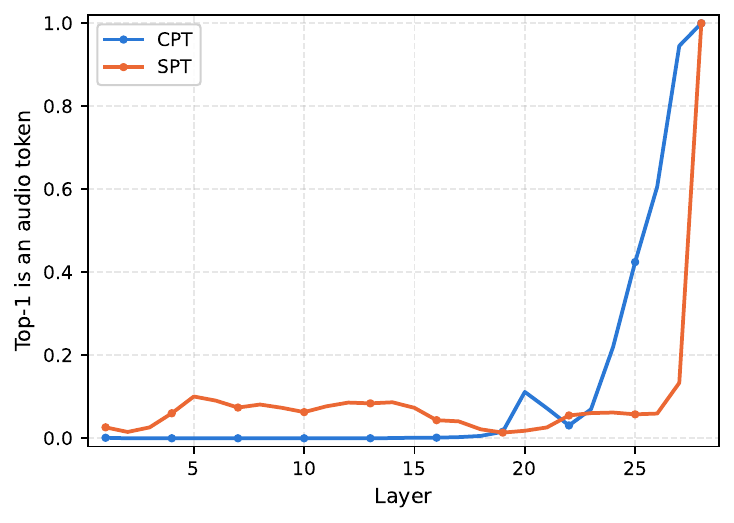}
        \caption{Audio-token region}
        \label{fig:logit_lens_audio}
    \end{subfigure}

    \caption{
    Logit-lens analysis of layer-wise modality alignment in CPT and SPT.
    For each intermediate layer, we project the hidden states through the LM head and measure the fraction of positions whose top-1 prediction belongs to the target-modality vocabulary.
    Both CPT and SPT are trained with the same final cumulative allocation of 170B text tokens and 30B audio tokens.
    }
    \label{fig:logit_lens}
\end{figure}

\section{Layer-Wise Modality Alignment Through the Logit Lens}
\label{app:logit_lens}

We perform a logit-lens analysis to examine how the layer-wise representations differ between SPT and CPT.
The logit lens applies the LM head to the hidden state of each intermediate layer and interprets the resulting logits as a vocabulary distribution~\citep{logit_lens}.
Following \citet{wendler2024llamas}, who analyze layer-wise language behavior in multilingual LLMs, we extend this analysis to the text--audio setting.
We compare a CPT model,
\(\mathrm{T}_{s}(100\mathrm{B})+\mathrm{T}_{c}(70\mathrm{B})\mathrm{A}_{c}(30\mathrm{B})\),
and an SPT model,
\(\mathrm{T}_{s}(170\mathrm{B})\mathrm{A}_{s}(30\mathrm{B})\),
which have the same cumulative text–audio allocation.
We perform the analysis on the ASR test set, and Figure~\ref{fig:logit_lens} reports the average results over the full test set.

An ASR sequence consists of an audio-token region followed by a transcript-text region.
For each layer, we project the hidden states through the LM head.
In the audio-token region, we measure the fraction of positions whose top-1 prediction belongs to the audio vocabulary.
In the transcript-text region, we measure the fraction whose top-1 prediction belongs to the text vocabulary.
This allows us to compare how each region becomes aligned with its target modality across layers.

As shown in Figure~\ref{fig:logit_lens}, the main difference between CPT and SPT appears in the transcript-text region.
CPT keeps its top-1 predictions in the text vocabulary across almost all intermediate layers.
In contrast, SPT shows high text alignment in the early layers, lower text alignment in the middle layers, and then returns to the text vocabulary in the later layers.
This suggests that the intermediate-layer states of CPT remain more strongly aligned with the text vocabulary, while this alignment becomes weaker in the middle layers of SPT.

In the audio-token region, CPT and SPT show a similar overall pattern.
Both models remain mostly text-oriented in the early and middle layers, and then rapidly shift toward the audio vocabulary in the later layers.
SPT shows a slightly higher audio top-1 fraction than CPT in some middle layers, but the overall layer-wise transition is similar for the two models.

These results are qualitatively consistent with the view that representations formed during text-only pretraining can remain strongly reflected in the intermediate layers after CPT.
In contrast, SPT shows a different layer-wise alignment pattern in the middle layers.
We do not claim that these representation differences directly cause the stronger text--audio trade-off of SPT.
Rather, the logit-lens analysis provides complementary evidence that the two training recipes differ not only in final text--audio performance, but also in their internal layer-wise modality organization, complementing the trade-off results in Section~\ref{sec:pretraining_order_comparison}.

\begin{table}[t]
\centering
\caption{
Examples of LibriSQA Part I and Part II used for supervised fine-tuning.
For readability, we show the transcript of the speech input; the model receives only the corresponding discrete audio tokens, not the transcript.
Both examples are constructed from the same LibriSpeech utterance.
}
\label{tab:librisqa_examples}
\begin{tabular}{p{0.12\linewidth} p{0.82\linewidth}}
\toprule
\textbf{Task} & \textbf{Example} \\
\midrule

\textbf{Part I}
&
\begin{minipage}[t]{\linewidth}
\textbf{Audio content:}
Giving a great slap of one hand on her back, the room was light and bright and roused Mary.
Perhaps the slap on her back might help a little too, and she felt the awkwardness of accounting for her presence to a little bustling old woman. \\[1mm]

\textbf{Question:}
What action startled Mary and made the room feel lively? \\[1mm]

\textbf{Answer:}
Giving a great slap of one hand on her back.
\end{minipage}
\\
\midrule

\textbf{Part II}
&
\begin{minipage}[t]{\linewidth}
\textbf{Audio content:}
Giving a great slap of one hand on her back, the room was light and bright and roused Mary.
Perhaps the slap on her back might help a little too, and she felt the awkwardness of accounting for her presence to a little bustling old woman. \\[1mm]

\textbf{Question:}
What effect did the slap on Mary's back have on her? \\[1mm]

\textbf{Choices:} \\
(A) It made her feel light and bright. \\
(B) It helped her become more awake and alert. \\
(C) It made her feel awkward. \\
(D) It made her feel a little embarrassed. \\[1mm]

\textbf{Answer:}
(B) It helped her become more awake and alert.
\end{minipage}
\\

\bottomrule
\end{tabular}
\end{table}

\section{Speech Question Answering Fine-Tuning Details}
\label{app:sft_speechqa_details}

We fine-tune all three pretrained models on LibriSQA~\citep{librisqa}.
Each example consists of a speech passage represented as discrete audio tokens, followed by a text question and a text answer.
LibriSQA contains two formats: Part~I (P1), an open-ended generation task, and Part~II (P2), a multiple-choice task.
We train separate models for the two formats.
Table~\ref{tab:librisqa_examples} shows representative examples constructed from the same LibriSpeech utterance.

For all three models, we fine-tune all model parameters using AdamW with a peak learning rate of \(2\times10^{-5}\), 3\% warmup followed by cosine decay, a global batch size of 128, and a maximum sequence length of 1,536.
The audio and question tokens are masked from the loss, and the causal language modeling loss is applied only to the answer and end-of-sequence tokens.
All models are trained for two epochs.

For evaluation, we follow the SpeechQA protocol of AudioBench~\citep{audiobench}.
We evaluate the P1 models on the LibriSQA P1 test set, PublicSG~\citep{audiobench}, SLUE-SQA5~\citep{shon-etal-2023-slue}, and SpokenSQuAD~\citep{lee2018spoken}.
We evaluate the P2 models on the LibriSQA P2 test set, CN College~\citep{hu-etal-2024-wavllm,audiobench}, and DREAM-TTS~\citep{sun-etal-2019-dream}.
P1 is evaluated with ROUGE-L, whereas P2 is evaluated with exact match.
Across all evaluation sets, the speech input provides the passage or dialogue and the question is given as text.

\begin{table}[t]
\centering
\caption{
Configuration of the MoE model with 64 experts and top-4 routing. The model contains approximately 5.62B total parameters, of which 0.66B are active per token.
}
\label{tab:moe_config}
\resizebox{0.65\linewidth}{!}{%
\begin{tabular}{ll}
\toprule
\textbf{Component} & \textbf{Value} \\
\midrule
\multicolumn{2}{l}{\textbf{Backbone}} \\
\midrule
Number of layers & 16 \\
Hidden size & 1,536 \\
Number of attention heads & 12 \\
Number of KV heads (GQA) & 2 \\
Sequence length & 2,048 \\
Vocabulary size & 158,272 \\
\midrule
\multicolumn{2}{l}{\textbf{MoE}} \\
\midrule
Number of experts & 64 \\
MoE top-$k$ & 4 \\
MoE FFN hidden size & 1,120 \\
MoE auxiliary loss coefficient & $1 \times 10^{-2}$ \\
\midrule
\multicolumn{2}{l}{\textbf{Parallelization and Scale}} \\
\midrule
Parallelization & TP=1 / PP=1 / EP=8 \\
Scale & active $\sim$0.66B / total $\sim$5.62B  \\
\bottomrule
\end{tabular}%
}
\end{table}

\begin{table}[t]
\centering
\small
\setlength{\tabcolsep}{4.5pt}
\renewcommand{\arraystretch}{1.05}
\caption{Text and audio performance across three random seeds in the Chinchilla-style 60B-token setting. Results are reported as mean $\pm$ standard deviation for different cumulative text--audio allocations and CPT transition strategies.}
\label{tab:seed_robustness_60b}

\resizebox{\columnwidth}{!}{%
\begin{tabular}{
    r@{:}l
    r@{\,$\pm$\,}l
    r@{\,$\pm$\,}l
    r@{\,$\pm$\,}l
    r@{\,$\pm$\,}l
    r@{\,$\pm$\,}l
    r@{\,$\pm$\,}l
    r@{\,$\boldsymbol{\pm}$\,}l
    r@{\,$\boldsymbol{\pm}$\,}l
}
\toprule
\multicolumn{2}{c}{}
& \multicolumn{4}{c}{Default CPT}
& \multicolumn{4}{c}{LR-Matched CPT}
& \multicolumn{4}{c}{Low-LR CPT}
& \multicolumn{4}{c}{SPT}
\\
\cmidrule(lr){3-6}
\cmidrule(lr){7-10}
\cmidrule(lr){11-14}
\cmidrule(lr){15-18}

\multicolumn{2}{c}{Text:Audio}
& \multicolumn{2}{c}{Text}
& \multicolumn{2}{c}{Audio}
& \multicolumn{2}{c}{Text}
& \multicolumn{2}{c}{Audio}
& \multicolumn{2}{c}{Text}
& \multicolumn{2}{c}{Audio}
& \multicolumn{2}{c}{Text}
& \multicolumn{2}{c}{Audio}
\\
\midrule

39 & 21
& 43.07 & 0.38
& 48.60 & 10.83
& 43.87 & 0.42
& 82.90 & 2.35
& 43.60 & 0.20
& 82.80 & 1.15
& $\mathbf{46.05}$ & $\mathbf{0.49}$
& $\mathbf{85.50}$ & $\mathbf{0.42}$
\\

42 & 18
& 44.00 & 0.17
& 76.77 & 8.07
& 44.77 & 0.23
& 83.20 & 2.08
& 43.97 & 0.21
& 77.50 & 9.21
& $\mathbf{45.23}$ & $\mathbf{0.25}$
& $\mathbf{84.63}$ & $\mathbf{1.00}$
\\

45 & 15
& 44.70 & 0.50
& 77.83 & 6.48
& 45.67 & 0.35
& 83.70 & 0.82
& 44.47 & 0.15
& 70.77 & 3.02
& $\mathbf{45.77}$ & $\mathbf{0.61}$
& $\mathbf{84.43}$ & $\mathbf{0.32}$
\\

48 & 12
& 45.13 & 0.21
& 62.97 & 29.92
& 45.87 & 0.15
& 80.77 & 1.19
& 44.97 & 0.55
& 73.30 & 11.03
& $\mathbf{46.10}$ & $\mathbf{0.20}$
& $\mathbf{81.97}$ & $\mathbf{0.42}$
\\

51 & 9
& 45.57 & 0.06
& 43.53 & 19.40
& 46.17 & 0.25
& 79.67 & 1.70
& 45.23 & 0.45
& 67.50 & 4.88
& $\mathbf{46.57}$ & $\mathbf{0.35}$
& $\mathbf{80.80}$ & $\mathbf{0.61}$
\\

\bottomrule
\end{tabular}%
}
\end{table}

\section{Detailed Results for the 30B-Token Text Backbone}
\label{app:results_30b}

Table~\ref{tab:seed_robustness_60b} provides the corresponding multi-seed results for the Chinchilla-style 60B-token setting.
Consistent with the 200B-token results, SPT exhibits lower audio performance variability than Default CPT across all evaluated allocations.
LR-Matched CPT also reduces audio performance variability relative to Default CPT across all evaluated allocations in the 60B-token setting.
Low-LR CPT reduces audio variability at four of the five allocations, but its effect is less consistent than that of LR-Matched CPT.
Nevertheless, SPT achieves higher mean text and audio performance than all three CPT variants at every evaluated allocation.

\end{document}